\documentclass{article}
\usepackage[english]{babel}
\usepackage[english]{babel}
\usepackage{amsthm}
\usepackage{mathtools}
\newtheorem{theorem}{Theorem}[section]
\newtheorem{lemma}[theorem]{Lemma}

\newtheorem{example}[theorem]{Example}

\usepackage{amsmath}
\usepackage{graphicx}
\usepackage[colorlinks=true, allcolors=blue]{hyperref}
\usepackage{cleveref}
\usepackage{booktabs}
\usepackage{siunitx}
\usepackage{natbib}
\usepackage{listings}
\usepackage{subfig}
\usepackage{bm}
\usepackage{pdfpages}
\usepackage{import}
\usepackage{float}
\usepackage{lipsum}
\usepackage{tikz}
\usetikzlibrary{calc}
\usepackage{caption}
\usepackage{amssymb}
\usepackage{amsfonts}
\usepackage{blindtext}
\usepackage{titlesec}
\usepackage[fontsize=12pt]{fontsize}
\usepackage[margin=1in]{geometry}
\usepackage{mathrsfs}
\usepackage{bbm}
\usepackage{multirow}
\usepackage{graphicx}

\title{Joint Frequentist and Posterior Validity in Multiple Testing via a Betting Framework}
\author{Jonathan Lin, Surya Tokdar}
\date{\today}

\begin{document}

\maketitle
\begin{abstract}
We introduce a frequentist betting framework for multiple testing and formalize a notion of ``bet-proofness,'' which represents a naturally desirable criteria for a rejection procedure. It is shown that a lack of bet-proofness leads to data-conditional degeneracy of frequentist false discovery rate control, and furthermore, that its attainment is fully characterized by control of the posterior false discovery rate under some prior. In particular, frequentist false discovery rate control without bet-proofness is too crude to protect against error rate control failure when conditioning on specific data regions. Our betting framework therefore motivates the construction of multiple testing procedures that are \textit{jointly valid}---those that control both the frequentist false discovery rate and posterior false discovery rate simultaneously. The search for a power-optimal jointly valid rejection rule is then formalized as a constrained numerical optimization problem, and within the oracle setting we provide a general solution to it in the form of a strong duality result; this is subsequently validated through a simple simulation. 

\end{abstract}
\section{Introduction}
Inspired by the work of \cite{muller2016credibility}, this paper introduces a betting framework for multiple testing in which an adversarial bettor observes the data and may wager against whether a rejection rule will successfully control the false discovery proportion. We call a rejection rule \textit{bet-proof} if no betting strategy yields positive expected profit for the bettor under every configuration of the hypothesis labels $\theta\in\Theta\subseteq\{0,1\}^n$, where $\theta_i=0$ denotes a null and $\theta_i=1$ denotes a signal. Although the betting framework is not directly motivated by a concern with error rate, it turns out that the specific notion of bet-proofness introduced in this paper offers a refinement of frequentist error rate control. This latter criteria most often materializes in terms of the frequentist false discovery rate (FDR), or the expected false discovery proportion under repeated sampling from the data $z|\theta$, which most modern multiple testing procedures aim to control at some nominal level $\alpha$ for all $\theta\in\Theta$ \citep{benjamini1995controlling}. We find that a rejection procedure that fails to be bet-proof must admit a positive-probability data region on which its conditional false discovery rate exceeds $\alpha$ for every $\theta$. In other words, bet-proofness guards against a form of data-conditional degeneracy of frequentist error rate control that is unaccounted for by controlling the frequentist FDR alone.

Interestingly, we also find that attainment of bet-proofness is fully characterized by the existence of a prior $\pi$ on $\Theta$ under which the \textit{posterior false discovery rate} is controlled at the nominal level $\alpha$. Here the posterior FDR refers to the expected false discovery proportion under the posterior law $\theta|z$ implied by the prior. Our notion of bet-proofness is therefore analogous to the results of \cite{muller2016credibility}, which characterize a frequentist notion of bet-proofness for confidence sets in terms of controlling a posterior miscoverage probability. Similar notions of bet-proofness as characterized by control of a posterior quantity have appeared under various names throughout the statistical literature on confidence sets \citep{buehler1959some, pierce1973some, robinson1977conservative}. By ensuring bet-proofness, posterior FDR control can be interpreted as a protective mechanism against data-conditional degeneracy of frequentist FDR control.

Although a lack of bet-proofness is undesirable, its fulfillment only guarantees the nonexistence of a common data region on which the conditional FDR is uncontrolled for all $\theta\in\Theta$; there may still exist data regions for which the conditional FDR is uncontrolled at \textit{some} $\theta$. Traditional frequentist FDR control therefore remains necessary to control the marginal error rate at each $\theta$. This motivates the study of rejection rules that are \textit{jointly valid}: rules that control both the frequentist FDR and posterior FDR at the same time. To construct such rules, bet-proofness tells us that we should start with a prior and then devise a rejection rule that thresholds the posterior FDR, but does so in a way that also respects frequentist FDR control; through an explicit construction we show that such rules do exist. Furthermore, since we are starting with a prior, we can take the \textit{prior-averaged number of true discoveries} as a notion of power. A natural question then arises: ``how does one construct a power-optimal jointly valid rejection rule?'' In the oracle setting, we formalize the search for such rules as a constrained numerical optimization problem, and characterize its solutions in terms of a strong duality result. 

Taken together, these results form a compelling link between frequentist and Bayesian interpretations of the error rate. Frequentist FDR control has historically been viewed as an ``honest'' criteria for multiple testing procedures, due to the fact that no prior knowledge about $\theta$ is imposed. This stands in contrast to Bayesian notions of error rate such as the posterior FDR. Despite this, Bayesian multiple testing procedures based on the \textit{local false discovery rate} \citep{efron2001empirical} have gained significant popularity in recent years, driven in large part by advancements in nonparametric empirical Bayes methodologies \citep{bogdan2008comparison, martin2012asymptotically, scott2015false}. Criticism is easily leveraged against this latter approach: what good is a Bayesian notion of FDR control if the frequentist FDR is not controlled? A sharper question then follows: if we have frequentist FDR control, then what does a Bayesian notion of FDR control buy us? Via the betting framework and our notion of bet-proofness, a concrete answer can be provided: control of the posterior FDR---a distinctly Bayesian notion of the false discovery rate---is precisely the mechanism that protects the marginal guarantees of frequentist FDR control from data-conditional, uniform-in-$\theta$ failure.

The main contributions of this paper are the betting framework introduced in Section \ref{sec:gamble} and the characterization of power-optimal jointly-valid rejection rules given in Section \ref{sec:joint}. Throughout the simulations we will employ simple Monte Carlo procedures to attain power-optimal joint validity; these are done in the oracle setting, in which a prior $\pi$ and the null and alternative densities are assumed to be known. In practice it may be feasible to pursue joint validity via an empirical Bayes approach---where a null proportion and alternative density are estimated from the data---but a thorough analysis of this is beyond the scope of the paper, and we leave the pursuit of it to future work. As such, the goal of this paper is not to advertise a single formalized methodology for obtaining joint validity, but is instead to justify its pursuit and to show that it is attainable.

\section{A Gambler's Perspective on Multiple Testing}\label{sec:gamble}

Betting frameworks have been introduced before to describe the ``reasonableness'' of confidence sets \citep{buehler1959some, pierce1973some, robinson1977conservative, muller2016credibility}. The basic premise is the following: let's say we observe data $z$ and construct a confidence set $C(z)$. An adversarial bettor also observes $z$, and then decides whether or not they want to place a wager against the event $\{\theta\in C(z)\}$. If they place a bet, then they lose $\frac{\alpha}{1-\alpha}$ if $\theta\in C(z)$ and they win $1$ if $\theta\notin C(z)$. Naturally, as a statistician interested in faithfully capturing where $\theta$ is, our goal is to construct a set $C(z)$ such that there exists no betting strategy for which the bettor can make positive expected profits for all values of $\theta$. Satisfying this condition constitutes what \cite{muller2016credibility} describe as \textit{bet-proofness}. A notable aspect of bet-proof confidence sets is that they are necessarily the superset of a $1-\alpha$ posterior credible set under some prior $\pi$ on $\Theta$. \citep{robinson1977conservative}. 

We now extend this notion to multiple testing. Let $\theta=(\theta_1,\ldots,\theta_n)\in\Theta := \{0,1\}^n \backslash \{1\}^n$ be a fixed, unknown parameter and let $z|\theta\sim p(\cdot|\theta)$. Let us denote $\delta:\mathcal{Z}\rightarrow \{0,1\}^n$ to be a rejection procedure, and define $R(z):=\{i:\delta_i(z)=1\}$ to be the rejection set, with the associated false discovery count $V_n(\theta,z) = \sum_{i\in R(z)}(1-\theta_i)$. The false discovery proportion can then be expressed as $\text{FDP}_n(\theta,z) = V_n(\theta,z)/(|R(z)|\vee 1)$. A gambler observes data $z$ and may decide whether or not they wish to bet via a randomized strategy, $\varphi:\mathcal{Z}\rightarrow[0,1]$. If they bet, the payoff for the bettor is:
\begin{equation}
    \begin{split}
        W(\theta,z) &= \frac{1}{|R(z)|\vee1}\sum_{i\in R(z)}[(1-\theta_i) - \alpha]\\
        &= (\text{FDP}_n(\theta,z) - \alpha)\mathbbm{1}\{R(z)\neq \emptyset\}
    \end{split}
\end{equation}
The bettor gains $(1-\alpha)/(|R(z)|\vee1)$ for every false discovery, and loses $\alpha/(|R(z)|\vee1)$ for every true discovery. Notably, the bettor only makes a profit if the false discovery proportion exceeds $\alpha$. We write the expected payoff as $G(\theta,\varphi) = \mathbb{E}_{\theta}[\varphi(z) W(\theta,z)]$, where $\mathbb{E}_\theta$ denotes an expectation over $z|\theta\sim p(\cdot|\theta)$, and we call a testing procedure bet-proof if there exists no strategy $\varphi$ such that $G(\theta,\varphi)> 0$ for all $\theta$. Equivalently, a bet-proof procedure satisfies:
\begin{equation}
    \begin{split}
\sup_{\varphi}\min_{\theta\in\Theta} G(\theta,\varphi)\leq 0        
    \end{split}
\end{equation}
Bet-proofness therefore stands as a purely frequentist concept; nowhere in this definition do we introduce a notion of randomizing over $\theta$. The reason we exclude $\{1\}^n$ from $\Theta$ is to keep the definition of bet-proofness non-vacuous; if $\{1\}^n$ were included in the support, then all multiple testing procedures would be bet-proof since no false discoveries are being made when all the hypotheses are signals. 

We now introduce some Bayesian quantities. For any prior $\pi$ over $\Theta$, denote by $L_i^\pi(z)$ the local false discovery rate under $\pi$, which can be written as:
\begin{equation}
    \begin{split}
       L_i^\pi(z) := \text{Pr}_\pi(\theta_i=0|z)= \frac{\sum_{\theta:\theta_i=0}\pi(\theta) p(z|\theta)}{\sum_{\theta} \pi(\theta)p(z|\theta)} 
    \end{split}
\end{equation}
This represents the post-data uncertainty in the hypothesis label $\theta_i$ \citep{efron2005local}, and underscores the Bayesian model in which $\theta\sim \pi(\cdot)$ and $z|\theta\sim p(\cdot|\theta)$. The posterior FDR can then be expressed as the average of the rejected local false discovery rates, $\mathbb{E}_\pi[\text{FDP}_n(\theta,z)|z]=\frac{1}{|R(z)|\vee 1}\sum_{i\in R(z)}L_i^\pi(z)$. It is important to clarify here that $L_i^\pi(z)$ is a generalized form of the more commonly used two-groups local false discovery rate, which takes advantage of an i.i.d. Bernoulli prior and product likelihood $p(z|\theta) = \prod_{i=1}^n f_{\theta_i}(z_i)$. The prior in $L_i^\pi(z)$, on the other hand, can be any discrete probability mass function over $\Theta$, and the likelihood function need not be in product form. With this in mind we can present the main theorem.
\begin{theorem}[Characterization Theorem]\label{thm:characterization}
    A multiple testing procedure $\delta$ is bet-proof if and only if there exists a prior $\pi$ on $\Theta$ such that:
\begin{equation}\label{eq:SC}
\frac{1}{|R(z)|\vee1}\sum_{i\in R(z)}L_i^\pi(z)\leq \alpha\text{ for }m_\pi\text{-a.e. }z
\end{equation}
\end{theorem}
Consequently, a bet-proof multiple testing procedure necessarily thresholds the posterior FDR under some prior $\pi$ on the hypothesis labels. Bet-proofness therefore stands as a curious example of a frequentist property that is fully characterized by a Bayesian procedure. Interestingly, it also has a useful interpretation in terms of the frequentist error rate; one way to see this is to analyze what happens when we don't have bet-proofness.
\begin{lemma}[Evil Sets]\label{lem:evilsets}
    Suppose $p(z|\theta)$ is a density with respect to a nonatomic dominating measure. Then a multiple testing procedure $\delta$ is not bet-proof if and only if there exists an ``\textit{evil set}'' $Z_b\subset \mathcal{Z}$ with $\text{Pr}_\theta(Z_b)>0$ for all $\theta$ such that:
    \begin{equation}
        \begin{split}
            \mathbb{E}_\theta[\text{FDP}_n(\theta,z)|z\in Z_b]>\alpha \text{ for all }\theta\in\Theta
        \end{split}
    \end{equation}
\end{lemma}
That is, without bet-proofness there is a data region $Z_b$ on which frequentist FDR control must necessarily fail for every $\theta$. This is undesirable for a multiple testing procedure; not being bet-proof puts into question whether the FDR control guarantees of a rejection rule are truly honest. We give a toy example here to illustrate the point:

\begin{example}[Benjamini-Hochberg]
    Let's say we have $n=2$ hypotheses, with $z_i|\theta_i=0\sim N(0,1)$ and $z_i|\theta_i=1\sim N(3,1)$. Set our control level at $\alpha=0.05$, and let $p_1,p_2$ denote the $p$-values associated with the observed test statistics. Define the evil set: $Z_b=\{z: p_1\leq 0.025, p_2\leq 0.05\}$. On $Z_b$, the Benjamini-Hochberg rule rejects both hypotheses, meaning that if $\theta = (0,0)$, then the FDR conditional on $Z_b$ is $1>\alpha$, and if $\theta = (0,1)$ or $(1,0)$, then the FDR conditional on $Z_b$ is $0.5>\alpha$. By Lemma \ref{lem:evilsets}, the Benjamini-Hochberg rule in this setting is not bet-proof.
\end{example}

Theorem \ref{thm:characterization} and Lemma \ref{lem:evilsets} taken together give posterior FDR control a very useful frequentist interpretation---it is precisely the mechanism that protects frequentist FDR control from uniform-in-$\theta$ data-conditional failure. This gives the frequentist skeptic a substantive reason to consider the error rate through a Bayesian lens. Bet-proofness alone, however, is not enough; Lemma \ref{lem:evilsets} tells us that being bet-proof buys us the non-existence of an evil set. This is not a particularly powerful property---it means that there exists no set $Z_b$ for which $\mathbb{E}_\theta[\text{FDP}_n(\theta,z)|z\in Z_b]>\alpha$ for all $\theta$, but there may still be \textit{some} $\theta$ for which this occurs. Bet-proofness therefore falls short of the guarantees of frequentist FDR control, which ensures marginal error rate control for every $\theta$. As such, one cannot simply substitute frequentist FDR control with bet-proofness---the two must be jointly enforced. A question then naturally arises: what rejection procedures accomplish this?

We offer a simple oracle example. Let's say we restrict ourselves to the setting where $z_i|\theta_i\sim f_{\theta_i}(\cdot)$ are conditionally independent, so $p(z|\theta) = \prod_{i=1}^n f_{\theta_i}(z_i)$. For some $0<\pi_0<1$ and each test statistic $z_i$, define the corresponding local false discovery rate:
\begin{equation}
    \begin{split}
    L_i(z) = \frac{\pi_0 f_0(z_i)}{\pi_0 f_0(z_i) + (1-\pi_0)f_1(z_i)}
    \end{split}
\end{equation}
This is the local false discovery rate under a Bayesian model in which $\theta_i\sim\text{Bernoulli}(1-\pi_0)$. To respect the definition of bet-proofness in which $\{1\}^n$ is excluded from the support of $\pi$, we define an alternative prior, $\tilde{\pi}(\theta) = \text{Pr}_\pi(\theta|\sum_{i=1}^n (1-\theta_i)\geq 1)$. That is, $\tilde{\pi}$ conditions on at least one null. It can be easily shown that:
\begin{equation}
    \begin{split}
        \tilde{L}_i(z) := \frac{\sum_{\theta:\theta_i=0} \tilde{\pi}(\theta) p(z|\theta)}{\sum_\theta \tilde{\pi}(\theta)p(z|\theta)} = \frac{L_i(z)}{1-\rho(z)}
    \end{split}
\end{equation}
with $\rho(z) = \text{Pr}_\pi(\theta = \{1\}^n |z)$. With this, we may define the $e$-value $e_i = \pi_0/\tilde{L}_i = \frac{\pi_0}{L_i}(1-\rho(z))$. This is a valid $e$-value since $\mathbb{E}_{z_i\sim f_0}[e_i]\leq \mathbb{E}_{z_i\sim f_0}[m(z_i)/f_0(z_i)] = 1$.  We define $e_{(1)}\geq\ldots\geq e_{(n)}$ to be the decreasing order statistics of these $e$-values, and then we define $k^*:=\max\{k: e_{(k)}\geq \frac{n}{k\alpha}\}$. It can be shown that rejecting all $z_i$ with $e_i \geq e_{(k^*)}$ leads to frequentist FDR control \citep{wang2022false}. This holds regardless of our choice of $e_i$, so long as it is a valid $e$-value. We may also reinterpret this procedure in terms of $\tilde{L}_i$. Notice that $e_i$ is monotonic in $\tilde{L}_i$, and thus:
\begin{equation}
    \begin{split}
        e_{(1)}\geq\ldots\geq e_{(n)}\text{ corresponds to }\tilde{L}_{[1]}\leq \ldots\leq \tilde{L}_{[n]}
    \end{split}
\end{equation}
Where $\tilde{L}_{[i]}$ are the increasing order statistics of the oracle local false discovery rates. Noting that $e_{(k)} = \pi_0/\tilde{L}_{[k]}$, we now have that $k^*=\max\{ k:\tilde{L}_{[k]} \leq \frac{\pi_0 k\alpha}{n}\}$. Bet-proofness then follows from the simple calculation:
\begin{equation}\label{eq:efdrcontrol}
    \begin{split}
        \frac{1}{|R(z)|\vee1}\sum_{i\in R(z)}\tilde{L}_i \leq \frac{1}{k^*\vee1}\sum_{i=1}^{k^*} \frac{\pi_0 k^* \alpha}{n} \leq \frac{\pi_0 k^* \alpha}{n} \leq \alpha 
    \end{split}
\end{equation}
The posterior FDR associated with this procedure is therefore controlled at level $\alpha$. From Theorem \ref{thm:characterization}, we have a simple oracle procedure that provably achieves both frequentist FDR control and bet-proofness.

\section{Joint Frequentist and Posterior Validity}\label{sec:joint}
The betting framework described above offers a practical frequentist interpretation of the posterior FDR, which subsequently gives motivation for the pursuit of \textit{jointly valid} rules---those that control both frequentist and posterior error rates. By Lemma \ref{lem:evilsets}, posterior FDR control rules out a single measurable data region, of positive probability under every configuration, on which the conditional frequentist FDR exceeds $\alpha$ for every configuration. While the $e$-value procedure presented at the end of Section \ref{sec:gamble} offers one methodology for this, its threshold $\pi_0k^*\alpha/n$ is overwhelmingly conservative (see Section \ref{sec:sims}); as a result, power-optimality is an additional criterion we aim to achieve. 

An enormous quantity of literature has been written on power-optimal multiple testing under either frequentist or Bayesian interpretations of error rate \citep{genovese2002operating, shaffer2004optimality, sun2007oracle, storey2007optimal, efron2008microarrays, finner2009false, arias2017distribution, basu2018weighted, heller2021optimal, rosset2022optimal, cao2022optimal}. Among the most famous of these is the Sun and Cai oracle procedure (SC) \citep{sun2007oracle}, which proposes the following: under a general prior $\pi$ on $\Theta$, take the local false discovery rates, $L_i^\pi(z) = \text{Pr}_\pi(\theta_i=0|z)$, order them such that $L_{[1]}^\pi(z)\leq\ldots\leq L_{[n]}^\pi(z)$, calculate $k^*:=\max\{k: \frac{1}{k}\sum_{i=1}^k L_{[i]}^\pi(z)\leq \alpha\}$, then reject all hypotheses $i$ with $L_i^\pi(z)\leq L_{[k^*]}^\pi(z)$. In addition to being bet-proof by construction, this procedure is known to obtain the maximum prior-expected true discovery count among all procedures achieving posterior FDR control: $\mathbb{E}_\pi[\text{FDP}|\mathcal{D}_n]\leq \alpha$. It need not, however, control the frequentist FDR. 

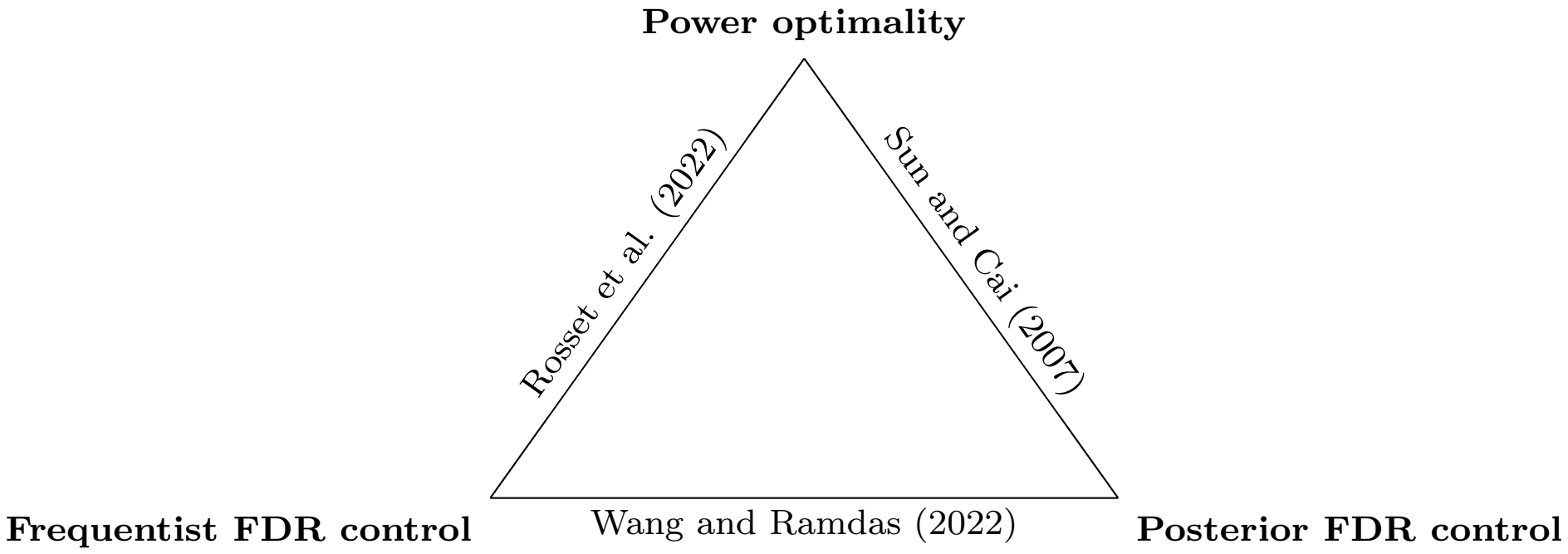
\begin{figure}[ht]
\centering
\begin{tikzpicture}[
    font=\scriptsize,
    every node/.style={align=center}
]

\coordinate (P) at (0,3.5);
\coordinate (F) at (-2.5,0);
\coordinate (B) at (2.5,0);

\draw[thin] (P) -- (F)
    node[midway, sloped, above, fill=white, inner sep=2pt]
    {Rosset et al. (2022)};

\draw[thin] (P) -- (B)
    node[midway, sloped, above, fill=white, inner sep=2pt]
    {Sun and Cai (2007)};

\draw[thin] (F) -- (B)
    node[midway, sloped, below, fill=white, inner sep=2pt]
    {Wang and Ramdas (2022)};

\node[anchor=south] at (P) {\textbf{Power optimality}};

\node[anchor=north east] at (F) 
    {\textbf{Frequentist FDR control}};

\node[anchor=north west] at (B) 
    {\textbf{Posterior FDR control}};

\end{tikzpicture}
\caption{The work of \cite{rosset2022optimal} gives power-optimal frequentist FDR control, while \cite{sun2007oracle} gives power-optimal posterior FDR control through the SC rejection rule. \cite{wang2022false}, via the $e$-value procedure of Section \ref{sec:gamble}, provides a simple means for attaining joint validity. Motivated by bet-proofness and a desire to avoid evil sets, we aim to find a rejection rule that achieves all three legs of the triangle simultaneously.}
\label{fig:triangle}
\end{figure}

A frequentist route is also available; the work of \cite{heller2021optimal} and \cite{rosset2022optimal} develops power-optimal rejection rules with error rate control by framing multiple testing as a numerical optimization problem. In particular, \cite{rosset2022optimal} describe a procedure that delivers power-optimal frequentist FDR control; that is, the frequentist FDR is controlled at level $\alpha$ for all $\theta$ while maximizing the expected number of true rejections under some fixed, user-specified vector of hypothesis labels. Notably, neither the SC rejection rule nor this latter procedure attempts to achieve joint validity; these procedures are therefore motivated solely by power maximization, and treat the implied statistical interpretation and error rate type as a modeling choice by the practitioner. From this, the $e$-value procedure, the SC rejection rule, and the procedure described in \cite{rosset2022optimal} each accomplish one leg of a figurative triangle (see Figure \ref{fig:triangle}): the first obtains joint frequentist and posterior validity, the second achieves power-optimal posterior FDR control, and the third achieves power-optimal frequentist FDR control. Motivated by bet-proofness, we now aim to unify all three under a single procedure by constructing a rejection rule that achieves power-optimal joint validity.  

\subsection{The General Solution}\label{sec:strongduality}

The model we operate under specifies the two-groups structure using a general exchangeable prior $\pi$ over $\Theta:=\{0,1\}^n\backslash\{1\}^n$ and a product likelihood, $z_i|\theta_i \sim f_{\theta_i}(\cdot)$ with $0<f_0,f_1<\infty$. Exchangeability tells us that every configuration of $\theta$ with the same number of nulls is equally likely. We define the following quantities, all of which are computable given knowledge of $\pi$, $f_0$, and $f_1$:

\begin{enumerate}
    \item The null count, $M(\theta) := \sum_{i=1}^n (1-\theta_i)$
    \item The probability of $j$ nulls, $w_j := \text{Pr}_\pi(M(\theta)=j)$. Assume that $w_j>0$ for some $1\leq j\leq n-1$. 
    \item The density of the data given $j$ nulls, $g_j(z):=\text{Pr}_\pi(z|M(\theta)=j) = {n\choose j}^{-1} \sum_{\theta:M(\theta)=j} p(z|\theta)$.
    \item The marginal density of the data, $m_\pi(z):=\text{Pr}_\pi(z) = \sum_{j=1}^n w_j g_j(z)$
    \item The $i$th observed likelihood ratio, $r_i:= f_0(z_i)/f_1(z_i)$. Assume that ties among $r_i$ occur with probability zero.
    \item The probability of hypothesis $i$ being null conditional on both the data and the number of nulls: $\ell_{j,i}(z)= \text{Pr}_\pi(\theta_i=0|M(\theta)=j,z)$. To handle cases where $w_j=0$, define $\ell_{j,i}(z):=\sum_{\theta:M(\theta)=j, \theta_i=0} p(z|\theta)/\sum_{\theta:M(\theta)=j}p(z|\theta)$. This agrees with $\text{Pr}_\pi(\theta_i=0|M(\theta)=j,z)$ when $w_j>0$.
    \item The average of the $k$ smallest values of $\ell_{j,i}$, $d_{j,k}(z):=\frac{1}{k}\sum_{s=1}^k \ell_{j,[s]}(z)$, $d_{j,0}(z)=0$. 
    \item The local false discovery rate, $L_i^\pi(z) := \text{Pr}_\pi(\theta_i=0|z)$
    \item The posterior FDR with $k$ rejections, or the average of the $k$ smallest local false discovery rates, $q_k(z) := \frac{1}{k}\sum_{s=1}^k L_{[s]}^\pi(z)$, $q_0(z)=0$.
    \item The SC rejection threshold, $K_B(z) := \max\{0\leq k\leq n: q_k(z)\leq \alpha\}$
    \item The rejection set based on a rejection threshold $K$, $R_{K}:= \{[1],\ldots,[K]\}$, where $[i]$ denotes the index of the $i$th smallest $L_i^\pi(z)$. 
\end{enumerate}

Notably, we make two additional assumptions: that $w_j>0$ for some $1\leq j\leq n-1$, and that ties among $r_i$ almost surely don't occur. For the results that appear later in this paper, we will require a common ordering between $L_i^\pi(z)$ and $\ell_{j,i}(z)$. Indeed, it turns out that the two quantities follow the same ranking as the likelihood ratios, $r_i$.

\begin{lemma}[Likelihood Ratio Ranking]
Let us define $S$ to be any set of null indices. We define the elementary symmetric polynomial $e_j(r)$ to be $e_j(r):= \sum_{S:|S|=j}\prod_{i\in S}r_i$, which is simple to compute. Writing $e_j(r_{-i}):=\sum_{S:|S|=j, i\notin S} \prod_{s\in S}r_s$, $\ell_{j,i}(z)$ can be expressed as:
\begin{equation}
    \begin{split}
        \ell_{j,i}(z)&= \frac{r_i e_{j-1}(r_{-i})}{e_j(r)}
    \end{split}
\end{equation}
Consequently, we have that $r_i<r_l$ implies that $L_i^\pi (z)< L_l^\pi(z)$ and $\ell_{j,i}(z) < \ell_{j,l}(z)$ for all $1\leq j\leq n-1$.
\end{lemma}
While $K_B(z)$ refers specifically to the SC rejection count, we denote by $K(z)$ any generic rejection count, which subsequently characterizes a rejection rule $R_{K(z)} = \{[1],\ldots,[K(z)]\}$. Then the following result holds:

\begin{theorem}[FDR Representation]\label{thm:errorrates}
Define $A_k:=\{z: K(z)\geq k\}$ and $b_{j,k}(z) = g_j(z)(d_{j,k}(z) - d_{j,k-1}(z))$. Let $B_j$ be a measure over the augmented space $\mathcal{Z}\times \{1,\ldots,n\}$ with density $b_{j,k}$ and denote $\Gamma_K:=\{(z,k): k\leq K(z)\}$. For permutation-invariant $K(z)$, the expected false discovery proportion under any configuration of hypothesis labels, $\theta$, can be expressed in the following equivalent ways:
\begin{equation}
    \begin{split}
        \text{FDR}_\theta(R_{K(z)}) &= \int g_j(z) d_{j,K(z)}(z)dz ; \hspace{10pt} M(\theta)=j\\
        &= \sum_{k=1}^n \int_{A_k} b_{j,k}(z)dz\\
        &= B_j(\Gamma_K)
    \end{split}
\end{equation}
Lastly, if $K_1(z)\leq K_2(z)$ pointwise in $z$, and both $K_1$ and $K_2$ are permutation-invariant, then $\text{FDR}_\theta (R_{K_1})\leq \text{FDR}_\theta(R_{K_2})$ for every $\theta\in\Theta$. 
\end{theorem}
For the remainder of this paper, assume that the rejection count $K(z)$ is permutation-invariant. With this, $\text{FDR}_\theta$ depends only on the number of nulls in that particular configuration of hypothesis labels $\theta$; thus, frequentist FDR control boils down to $n$ constraints rather than $2^n-1$ constraints. Instead of writing $\text{FDR}_\theta(R_K)\leq \alpha$ for all $\theta\in\Theta$, we can write $F_j(K):=\text{FDR}_j(R_K)\leq \alpha$ for $j=1,\ldots, n$. 

A notion of power is now needed. While the SC rejection rule obtains the maximum posterior true discovery count among rules controlling the posterior FDR, in order to define an optimization problem that respects frequentist FDR control, we require a notion of power that is averaged over the data space. We therefore turn to the \textit{prior-averaged number of true discoveries}, defined as $P_\pi(K(z)) = \int m_\pi(z) u_{K(z)}(z)dz$, with $u_k(z) = \sum_{s=1}^k (1-L_{(s)}^\pi(z))$. The quantity $u_k$ represents the posterior (data-conditional) expected number of true discoveries after rejecting the $k$ smallest local false discovery rates, and $P_\pi$ simply averages this over the $z$-space as well. With this notion of power, it suffices to restrict ourselves to rules that reject the indices associated with the smallest local false discovery rates; doing so leads to no loss in power, nor an increase in either posterior or worst-case frequentist FDR (see the supplementary).


Our goal is to find a function $K(z)$ such that its implied rejection set $R_{K(z)}$ satisfies both frequentist and posterior FDR control while maximizing power. Via the representation of FDR given in Theorem \ref{thm:errorrates}, this can be formalized as a constrained optimization problem:
\begin{equation}\label{eq:optproblem}
    \begin{split}
        \max_{K(z)}\int m_\pi(z) u_{K(z)}(z)dz \text{ subject to } \begin{cases}
        K(z) \text{ is permutation-invariant}\\
   0\leq K(z)\leq K_B(z) \\
    \int g_j(z) d_{j,K(z)}(z)dz\leq \alpha, \hspace{5pt}j=1,\ldots,n
\end{cases}
    \end{split}
\end{equation}
If a rule $K(z)$ satisfies the right hand side of (\ref{eq:optproblem}), we call it a \textit{feasible rule}. How does one solve this optimization problem is the question we now aim to answer. Introducing constants $\lambda_j\geq 0, j=1,\ldots,n$, we may write $L(k,\lambda) = \int m_\pi(z) u_k(z)dz  + \sum_{j=1}^n \lambda_j(\alpha - F_j(k))$ to be the Lagrangian of (\ref{eq:optproblem}). Defining $s_\lambda(z,k ) := m_\pi(z)u_k(z) - \sum_{j=1}^n \lambda_j g_j(z) d_{j,k}(z)$, we can proceed with the following calculations to obtain the dual function:

\begin{equation}\label{eq:calculationsdual}
    \begin{split}
        L(k,\lambda) &= \int m_\pi(z)u_k(z) dz + \sum_{j=1}^n \lambda_j(\alpha - F_j(k))\\
        &= \alpha\sum_{j=1}^n\lambda_j + \int m_\pi(z)u_k(z)dz - \sum_{j=1}^n \lambda_j \int g_j(z) d_{j,k}(z)dz\\
        &= \alpha\sum_{j=1}^n \lambda_j + \int s_\lambda(z,k)dz
    \end{split}
\end{equation}
The associated dual function $D(\lambda)$ maximizes $L(K(z),\lambda)$ over all permissible choices of $K(z)$. Since $0\leq K(z)\leq K_B(z)$, choosing a maximal $K(z)$ amounts to choosing one value $0\leq k\leq K_B(z)$ for each $z$; as a result the maximum can move into the integrand and the dual function is given by:
\begin{equation}
    \begin{split}
        D(\lambda) = \sup_{0\leq K(z)\leq K_B(z)}L(K(z),\lambda) = \alpha\sum_{j=1}^n \lambda_j + \int \max_{0\leq k\leq K_B(z)} s_\lambda(z,k)dz
    \end{split}
\end{equation}
The definition of $L(k,\lambda)$ tells us that if a function $K(z)$ is feasible, then $P_\pi(K(z))\leq L(K(z),\lambda)$, since feasibility implies that $\sum_{j=1}^n \lambda_j(\alpha-F_j(k))\geq 0$. It then follows that $P_\pi(K(z))\leq D(\lambda)$, since $D(\lambda)$ is a maximum over $L(K(z),\lambda)$. This is the notion of \textit{weak duality} which is implied directly by the construction of the Lagrangian. A solution to the optimization problem (\ref{eq:optproblem}) would require \textit{strong duality}; that is, for a careful choice of $\lambda^*$, when can we say that $\sup_{K}P_\pi(K(z)) = D(\lambda^*)$? The following result answers this.
\begin{theorem}[Strong Duality]\label{thm:strongduality}
    With $f_0, f_1$ having Lebesgue densities, so long as $\alpha>0$, it is the case that an optimal solution to (\ref{eq:optproblem}) exists and a minimizer $\lambda^*$ of $D(\lambda)$ exists. Furthermore, $V^*:= \sup\{\int m_\pi(z)u_{K(z)}(z)dz: K(z) \text{ is feasible}\}$ satisfies $V^* = D(\lambda^*)$. With this, a rule $K^*(z)$ satisfies (\ref{eq:optproblem}) if and only if it is feasible, $\sum_{j=1}^n \lambda_j^* (\alpha- F_j(K^*(z)))=0$, and $s_{\lambda^*}(z,K^*(z)) = \max_{0\leq k\leq K_B(z)}s_{\lambda^*}(z,k)$ for almost every $z$.
\end{theorem}

If $s_{\lambda^*}(z,k); 0\leq k\leq K_B(z)$ admits a unique maximizer for almost every $z$, then Theorem \ref{thm:strongduality} implies a straightforward route to solving the optimization problem in (\ref{eq:optproblem}): first, find the vector $\lambda^*$ that minimizes $D(\lambda)$, and after this, calculate $K^*(z) = \text{arg max}_{0\leq k\leq K_B(z)}s_{\lambda^*}(z,k)$. Since the SC rule $K_B(z)$ is a fixed rejection rule, this second step is simply checking a finite number of values $s_{\lambda}(z,k): 0\leq k\leq K_B(z)$ and seeing which one is largest. It turns out that the maximizer of $s_{\lambda^*}$ is unique under some simple regularity conditions.
\begin{lemma}[Unique Maximizer]\label{lem:uniquemax}
    Suppose $f_0$ and $f_1$ are real-analytic and $f_1(z)\neq f_0(z)$ on a set of positive Lebesgue measure. Define $\lambda_j^\circ := n(n-j)w_j /j$. Then the maximizer of $s_{\lambda}(z,k);0\leq k\leq K_B(z)$ is unique for almost every $z$ when $\lambda\neq \lambda^\circ$, and when $\lambda=\lambda^\circ$, uniqueness holds almost everywhere on the set $\{K_B(z)<n\}$. 
\end{lemma}

The only substantive conditions of Lemma \ref{lem:uniquemax} are those regarding the null and alternative densities $f_0$ and $f_1$. Examples of $f_0$ and $f_1$ that are real-analytic include Gaussian densities and Gaussian location mixtures. While non-uniqueness remains possible for the degenerate multiplier $\lambda^\circ$, whether $\lambda^* = \lambda^\circ$ can be easily checked given $\lambda^*$. Without a guarantee of a unique maximizer, a numerical solution would require far more nuanced machinery: Theorem \ref{thm:strongduality} tells us that, in addition to maximizing $s_{\lambda^*}$, $K^*$ would also have to be feasible and satisfy $\sum_{j=1}^n \lambda_j^*(\alpha - F_j(K^*))=0$ to be a solution to (\ref{eq:optproblem}).

Restricting ourselves to the scenario in which the maximizer of $s_{\lambda^*}$ is unique, we now consider the problem of practical implementation. A nice property of $s_\lambda$ is that it is a linear function in $\lambda$ with respect to otherwise known quantities. Thus, given $\lambda$, $s_\lambda$ can be computed exactly. The issue in computing $D(\lambda)$ is that it involves an integral over $z$ --- this is an $n$-dimensional integral, and cannot be approximated by quadrature. A crude but straightforward approach would be to use a Monte Carlo proxy, $\hat{D}(\lambda)$:
\begin{equation}
    \begin{split}
        \hat{D}(\lambda) = \alpha\sum_{j=1}^n \lambda_j + \sum_{s=1}^N w_s \max_{0\leq k\leq K_B(z_s)}s_\lambda(z_{(s)}, k)
    \end{split}
\end{equation}
where $w_s$ are Monte Carlo weights $w_s = 1/(q(z_{(s)})N)$,  $q(\cdot)$ is a proposal density, and $z_{(s)}$ are samples from $q(\cdot)$. We note that $\hat{D}(\lambda)$ is a convex function in $\lambda$ (the maximum of a set of linear functions is convex), and so minimizing it with respect to $\lambda$ should be attainable using off-the-shelf numerical optimization algorithms. Of course, more elegant procedures are likely available with techniques from numerical analysis, but we leave this avenue open for future work.

\subsection{A Restricted Family}\label{sec:restricted}

Section \ref{sec:strongduality} offers a solution to the general optimization problem (\ref{eq:optproblem}). Upon initially seeing the optimization problem, a naive solution may be to simply take the SC rejection rule and move its threshold down from $\alpha$ until frequentist FDR is also controlled. Recent years have seen the SC rejection rule become increasingly popular as a result of its simple implementation and strong empirical performance; could it be the case that the general solution to (\ref{eq:optproblem}) is somehow well-approximated by a threshold reduction in the SC rejection rule? In this section we propose a simple Monte Carlo procedure for finding such a threshold, and in Section \ref{sec:sims} we will investigate whether there is a substantial difference in numerical performance between the reduced SC rule and the general solution. 

Consider the restricted family of Sun and Cai rejection rules. This family is characterized by the set of cutoff points, $K_t(z) = \max\{0\leq k\leq n: q_k(z)\leq t\}: t\in[0,\alpha]$. It is important to emphasize why this family simplifies things: firstly, notice that $q_k(z)$ is the posterior FDR given $z$; as such, the restriction of $t\in[0,\alpha]$ means that every rule $R_{K_t}(z)$ implied by this class automatically satisfies the posterior FDR control requirement. Furthermore, we note that $t_1\leq t_2$ implies that $K_{t_1}(z)\leq K_{t_2}(z)$ pointwise, which by Theorem \ref{thm:errorrates} gives $\text{FDR}_j(R_{K_{t_1}(z)})\leq \text{FDR}_j(R_{K_{t_2}(z)})$ for all $j$. Using the sum-of-integrals representation of $\text{FDR}_j$, we may write the error rate curve as:
\begin{equation}
\begin{split}
    \text{FDR}_j(R_{K_t(z)}) =  \sum_{k=1}^n \int \mathbbm{1}\{q_k(z)\leq t\}b_{j,k}(z)dz\hspace{10pt} b_{j,k}(z) = g_j(z)(d_{j,k}(z) - d_{j,k-1}(z))
\end{split}
\end{equation}
This is a non-decreasing function of $t$. Power is also non-decreasing, and so it suffices to find the rejection rule in the Sun and Cai family associated with the largest $t\in[0,\alpha]$ such that the frequentist FDR is controlled at level $\alpha$. That is, we aim to calculate $t^*:= \sup\{t\in[0,\alpha]: \max_{1\leq j\leq n} \text{FDR}_j(R_{K_t}(z))\leq \alpha\}$. The rejection set $R_{K_{t^*}(z)}$ trivially controls posterior FDR by virtue of being in the Sun \& Cai Family, controls frequentist FDR by construction, and is power-optimal by maximizing $t$ to satisfy these constraints.

Estimation of $t^*$ is simpler than what is seen in (\ref{eq:optproblem}); it suffices to estimate $\text{FDR}_j(R_{K_t(z)})$ over some candidate set for $t$. Towards this end, a useful decomposition is the measure representation of $\text{FDR}_j$ given by Theorem \ref{thm:errorrates}; recall that $\text{FDR}_j(R_{K(z)}) = B_j(\Gamma_K) = \sum_{k=1}^n \int \mathbbm{1}\{k\leq K(z)\} b_{j,k}(z)dx$. In the reduced Sun and Cai family of rejection rules, this becomes $\text{FDR}_j(R_{K_t(z)}) = B_j(q_k(z)\leq t)$. Now define $Q_j(\cdot) = B_j(\cdot)\cdot n/j$, which is a probability measure; one can show that $\text{FDR}_j(R_{K_t(z)})\leq \alpha\iff Q_j(q_k(z)\leq t)\leq n\alpha/j$ and $Q_j(k|z) = n/j\cdot (d_{j,k}(z) - d_{j,k-1}(z))$. The following theorem then gives us a straightforward procedure for estimating $t^*$.
\begin{theorem}[Sun \& Cai Family]\label{thm:SCfamily}
Letting $h_{j,t}(z):=\sum_{k=1}^n Q_j(k|z)\mathbbm{1}\{q_k(z)\leq t\}$, we have that $Q_j(q_k(z)\leq t) = \mathbb{E}_{z\sim g_j(\cdot)}[h_{j,t}(z)]$. Consequently, by the equivalence between $\text{FDR}_j$-thresholding and $Q_j$-thresholding, we may write:
\begin{equation}
\begin{split}
t^* = \sup\{t\in[0,\alpha]: \max_{1\leq j\leq n}j/n\cdot \mathbb{E}_{z\sim g_j(\cdot)}[h_{j,t}(z)] \leq \alpha\} 
\end{split}
\end{equation}
\end{theorem}

Notably, $h_{j,t}(z)$ is fully computable, and given oracle knowledge of $f_0$ and $f_1$, one can easily sample $z\sim g_j$. Thus, a direct Monte Carlo procedure can be implemented for the Sun and Cai family to calculate $t^*$ and a frequentist-adjusted SC rejection rule. 
\begin{enumerate}
    \item For each $j$, draw $z_j^{(1)},\ldots, z_j^{(N)}\sim g_j$.
    \item Calculate $\hat{G}_j(t)=\frac{1}{N}\sum_{i=1}^N h_{j,t}(z_j^{(i)})$ as an estimate of $Q_j(q_k(z)\leq t)$. $\hat{G}_j(t)$ is a monotonically increasing function in $t$, and changes values precisely at the points $q_k(z_j^{(i)})\leq \alpha$.
    \item Calculate the index set $T_j := \{q_k(z_j^{(i)}): 1\leq i \leq N, 1\leq k\leq n,q_k(z_j^{(i)})\leq \alpha\}\cup\{0\}$.
    \item Calculate $\hat{t}_j:=\max\{t\in T_j: \hat{G}_j(t)\leq n\alpha/j\}$ and define $\hat{t}^* = \min_{1\leq j\leq n} \hat{t}_j$. Then reject the $K_{\hat{t}^*}(z)$-smallest local false discovery rates.
\end{enumerate}

The content of Theorem \ref{thm:SCfamily}, combined with the measure representation of $\text{FDR}_j$, gives us a simple Monte Carlo approach towards estimating the expected false discovery proportion under any configuration of hypothesis labels. Of course, developing this into a more formal methodology would require handling scenarios where $t^*$ may not be attainable, or where the error rate curve $F_j$ may jump past $\alpha$ at $t^*$---for the simulations in Section \ref{sec:sims}, however, the procedure described above is sufficient. As stated at the beginning of this section, the procedure $R_{K_{t^*}(z)}$ is only optimal \textit{within} the Sun and Cai family, and the general solution in Theorem \ref{thm:strongduality} has power at least as large as that of $R_{K_{t^*}(z)}$. How large this gap is remains a pertinent statistical question; Section \ref{sec:sims} will explore this thread through a numerical simulation and will offer an example that admits a large power gap. Indeed, we find that the frequentist error rate curves of rejection rules in the SC family increase too quickly to uniformly control without a severe reduction in rejection count.

\section{Simulations}\label{sec:sims}
We now present some simulation studies to demonstrate how the procedures laid out in Sections \ref{sec:strongduality} and \ref{sec:restricted} lead to power optimal joint frequentist-and-posterior validity. Towards this end, we implement the Monte Carlo procedures described above to solve for solutions to (\ref{eq:optproblem}) and $t^*$. It must be emphasized here that our purpose in presenting these simulations is not to argue that the specific Monte Carlo methods proposed in this paper are somehow the ``best option'' for practical implementation---on the contrary, we acknowledge that faster and more elegant solutions likely exist \citep{pressa2007numerical}. Instead, we treat these simulations as a proof of concept that gives convincing evidence that the characterization given in Theorem \ref{thm:strongduality} does indeed yield optimal solutions.  

We recall that our procedure requires an estimate of the minimizer $\lambda^*$ of the dual function $D(\lambda)$. Following what was described in Section \ref{sec:joint}, we proceed with the following Monte Carlo procedure for estimating $K^*(z)$:
\begin{enumerate}
    \item Define the proposal density $q(z) = \frac{1}{n}\sum_{j=1}^n g_j(z)$ and draw $z_{(s)}\sim q(\cdot)$ for $s=1,\ldots,N$. For each $s$, calculate $w_s = (N\cdot q(z_{(s)}))^{-1}$.
    \item Define the Monte Carlo proxy as $\hat{D}(\lambda) = \alpha\sum_{j=1}^n \lambda_j + \sum_{s=1}^N w_s \max_{0\leq k\leq K_B(z_{(s)}) }s_\lambda(z_{(s)}, k)$. 
    \item Solve $\hat{\lambda}^* = \text{arg min}_{\lambda\geq 0}\hat{D}(\lambda)$ via L-BFGS-B.
    \item Solve $K^*(z):=\text{arg max}_{0\leq k\leq K_B(z)} s_{\hat{\lambda}^*}(z,k)$. 
\end{enumerate}
We compare this procedure with the SC rejection rule ($K_B$), Benjamini-Hochberg (BH), the optimal SC-family rule ($K_{t^*}$, see Section \ref{sec:restricted}), the rule that rejects the smaller number of local false discovery rates between $K_B$ and BH ($\min(K_B, \text{BH})$), the power-optimal FDR-controlling procedure of \cite{rosset2022optimal} (OMT-F), and the $e$-value procedure described in Section \ref{sec:gamble} (e-BH). 

We proceed with a modified two-groups model. Let $M(\theta) = \sum_{i=1}^n (1-\theta_i)$ denote the null count of any fixed configuration of hypothesis labels and let $0<\pi_0<1$. We let the hypothesis labels $\theta\in\Theta$ be drawn from the probability mass function $\tilde{\pi}(\theta)$.
\begin{equation}
    \begin{split}
        \tilde{\pi}(\theta) = \frac{\pi_0^{M(\theta)}(1-\pi_0)^{n-M(\theta)}}{1-(1-\pi_0)^{n}}, \hspace{5pt} \theta\in \Theta
    \end{split}
\end{equation}
This can alternatively be viewed as the conditional distribution of a sequence of i.i.d. Bernoulli hypothesis labels, conditioned on at least one null. That is, if $\pi(\theta) = \pi_0^{M(\theta)}(1-\pi_0)^{n-M(\theta)}$, then $\tilde{\pi}(\theta) = \text{Pr}_\pi(\theta|M(\theta)\geq 1)$. $\tilde{\pi}$ can be considered the simplest modification of $\pi$ that respects the support $\Theta$. With it, the local false discovery rate can be calculated as:
\begin{equation}
    \begin{split}
        L_i^{\tilde{\pi}}(z) = \frac{\sum_{\theta:\theta_i=0} \tilde{\pi}(\theta)p(z|\theta)}{\sum_\theta \tilde{\pi}(\theta)p(z|\theta)}
    \end{split}
\end{equation}
The procedures described in Section \ref{sec:joint} can be carried out using this choice of the local false discovery rate. The specific simulation carried out below uses $f_0(z) = N(z;0,1)$, $f_1(z) = N(z;2,1)$, and $\pi_0 = 0.5$. We consider a small sample size of $n=20$. OMT-F requires the user to select a vector of hypothesis labels under which the expected number of true discoveries is to be maximized. For this we choose a configuration with $j_0=10$ nulls. With $n=20$ and the prior $\tilde{\pi}(\theta)$ specified above, this is very close to the mean of $\theta$. The optimization problem of OMT-F can then be carried out using methods very similar to what was described in Section \ref{sec:joint} (see the supplementary and the content of \cite{rosset2022optimal}). 

\begin{figure}[H]
    \centering
    \begin{minipage}{0.95\textwidth}
        \centering
        \includegraphics[width=\linewidth]{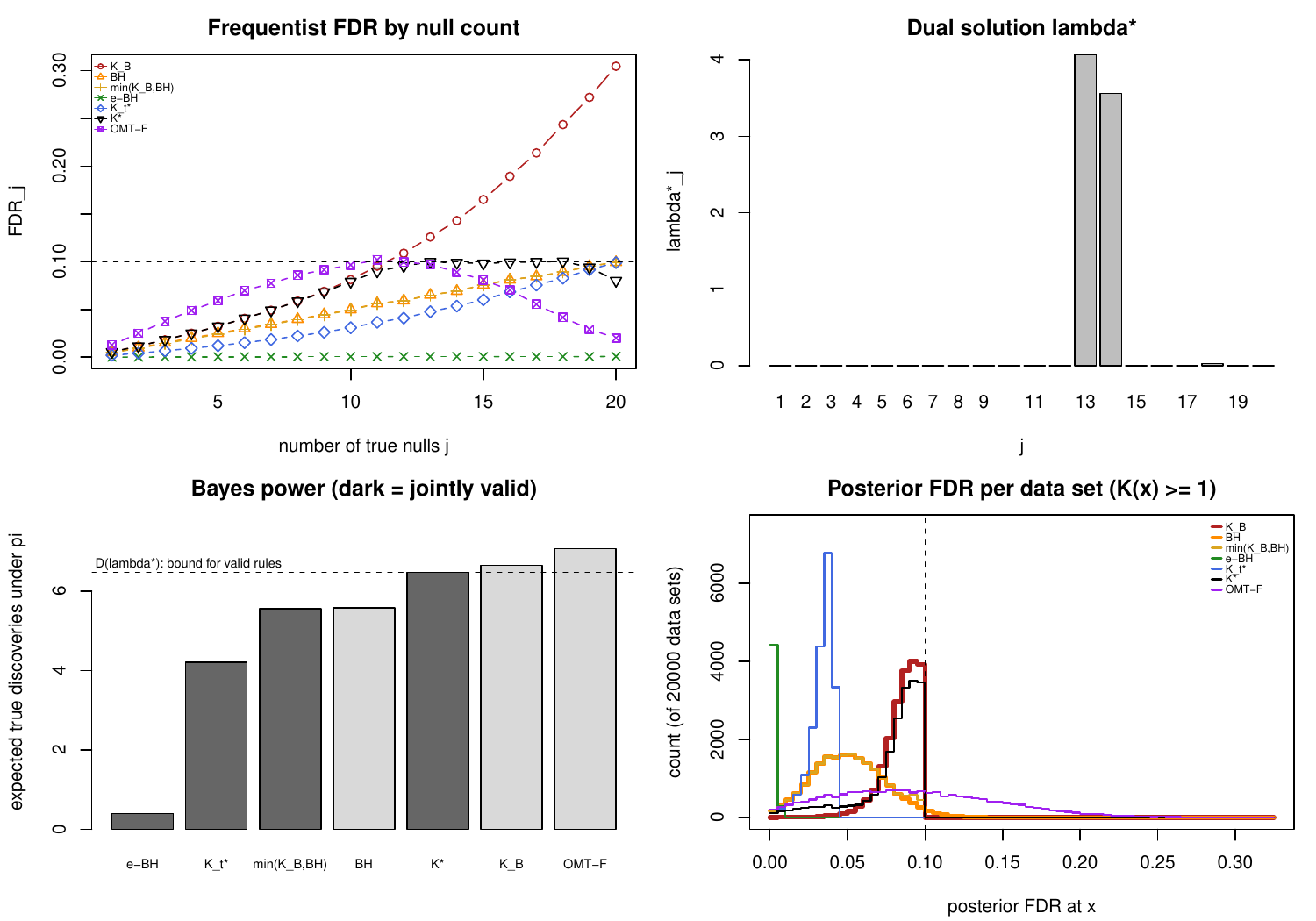}
    \end{minipage}

    \caption{Top left panel displays the frequentist FDR curve with the number of nulls on the $x$-axis and the error rate on the $y$-axis. Top right panel displays the values of $\lambda^*$. Bottom left panel displays the prior-averaged true discovery count for each procedure, with shaded-in procedures denoting a jointly-valid rule. Bottom-right panel displays a histogram of posterior false discovery rates, one for each of $20,000$ simulated datasets.}
    \label{fig:general-solution-simple}
\end{figure}
As seen in the histogram displaying power, $K^*$ achieves the third-greatest Bayes power after the SC rejection rule and OMT-F---notably, however, neither of these two latter rules are jointly valid. The SC rejection rule completely fails to control frequentist FDR, while OMT-F blows past the posterior FDR threshold. In comparison, we find that $K^*$ respects both frequentist and posterior error rate thresholds, while maintaining a fairly small power gap. Its frequentist error rate curve reaches $0.1$ faster than most other rules and, unlike OMT-F, closely borders that level for nearly half of the $j$-indices, indicating a willingness to expend FDR budget in exchange for more discoveries. Similarly, the posterior error rate histogram for $K^*$ hugs the $\alpha$-threshold in a manner comparable with that of the SC rule. 

With the sole exception of the SC rejection rule and OMT-F, all other candidate rules exhibit less power than $K^*$. In particular, these alternative rules lag substantially in how quickly their error rate curves reach $\alpha=0.1$, indicating hesitation in spending their FDR budget. Benjamini-Hochberg additionally fails to control pointwise posterior FDR, and the $e$-BH rule, as a result of its ridiculously small threshold, rejects basically nothing. 

Notably, we find that there is a significant power gap between $K_{t^*}$ and $K^*$; while the former maintains joint validity, the reduction in power suggests that there may be a significant gap between the reduced Sun and Cai family and the unrestricted class of decision rules. We investigate this with a secondary set of simulations. Under precisely the same data-generating process as above, let us compare $K_\alpha=K_B$, $K_{t^*}$, and $K_{\alpha/10}, K_{2\alpha/10}, K_{3\alpha/10},\ldots, K_{9\alpha/10}$. These are all in the Sun and Cai family. The results are visualized below:

\begin{figure}[H]
    \centering
    \begin{minipage}{0.95\textwidth}
        \centering
        \includegraphics[width=\linewidth]{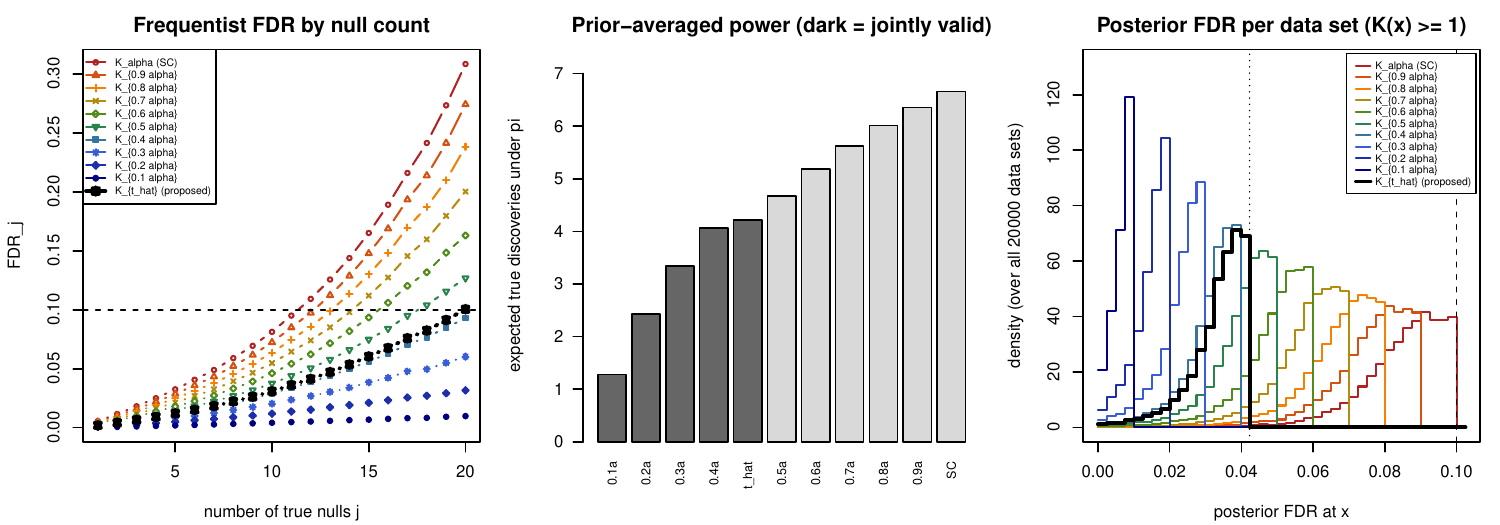}
    \end{minipage}

    \caption{Simulation results for the SC family. Left panel displays the frequentist FDR curves with the number of nulls on the $x$-axis and the error rate on the $y$-axis. Center panel displays the prior-averaged true discovery count for each procedure, with shaded-in procedures denoting a jointly-valid rule. Right panel displays a histogram of posterior false discovery rates, one for each of $20,000$ simulated datasets.}
    \label{fig:sc-family-simple}
\end{figure}
As can be seen from the plot on the left, rejection rules from the Sun and Cai family exhibit an error rate curve that increases very quickly in $j$---as a result, thresholding $\text{FDR}_j$ uniformly over $j$ requires reducing the posterior FDR threshold from $0.1$ to $\approx 0.04$. This subsequently leads to a significant reduction in Bayes power, even among rules only in the Sun and Cai family. This offers evidence that the generalized optimal rule implied by $K^*$ is not merely a naive reduction of the SC rejection threshold, but is instead something substantively different. 

Of course, these simulations are all done under the generous assumption of oracle knowledge; we take $f_0$, $f_1$, and the distribution of $\theta$ as known. More practical methodologies may involve estimating these quantities via empirical Bayes procedures \citep{efron2001empirical, martin2012nonparametric, scott2015false}, before using MCMC techniques to sample from these estimated densities and using these to calculate $K^*$. Whether joint validity survives in some form through these layers of estimation and sampling is a question we leave for future work.

\section{Discussion}
Several questions remain open. All of our results are stated in the oracle setting in which the prior and the alternative density are both known; whether joint validity can be somehow approximated when the local false discovery rates are estimated---for instance, by empirical Bayes---is the most methodologically pressing of these. On the computational side, the dual function of (\ref{eq:optproblem}) involves an $n$-dimensional integral which we approximate by a crude Monte Carlo proxy. More elegant numerical schemes are likely available \citep{pressa2007numerical}; we leave the pursuit of these to future work. Finally, the rule obtained from the Sun and Cai family is optimal only within that family, and we have not mathematically quantified the power lost relative to the solution of the general problem. Our simulations suggest that this gap may be large---perhaps it is the case that those rules in the Sun and Cai family exhibit error rate curves that increase too sharply to control without a severe reduction in power. 

The principal contribution of this paper is twofold: firstly, we formalize a betting framework that motivates jointly-valid multiple testing procedures, and secondly, we characterize the power-optimal solution to this as an oracle-solvable numerical optimization problem. Via bet-proofness and evil sets, Section \ref{sec:gamble} gives a compelling frequentist motivation for posterior FDR control. On its own, however, bet-proofness is a weak property; frequentist FDR control remains necessary to ensure that the marginal error rate does not exceed $\alpha$ under any $\theta$, thus giving motivation for \textit{jointly valid} procedures. Section \ref{sec:joint} and Theorem \ref{thm:strongduality} characterizes the search for the power-optima among such rules as a Lagrangian dual problem and shows that it is solvable in the oracle setting. Taken together, we believe these results motivate a shift away from procedures fully agnostic to the posterior false discovery rate, and form a well-justified bridge between frequentist and Bayesian interpretations of error rate.

In addition to its methodological implications, the betting framework of Section \ref{sec:gamble} also carries philosophical significance---a driving question in the field of empirical Bayes and multiple testing is the following: what, if anything, do we make of the local false discovery rate if we don't believe in our Bayesian assumptions? One answer has appeared in \cite{xiang2026frequentist} via a frequency-based reconstruction of the local false discovery rate, but the betting framework provides yet another scientifically relevant answer. The local false discovery rate---and the use of some prior over $\theta$---can be interpreted as precisely the mechanism that protects frequentist FDR control from data-dependent degeneracy. Regardless of whether the statistician is Bayesian or frequentist, they must acknowledge that without a witnessing prior---whether coincidental, estimated, or subjectively imposed---their frequentist error rate guarantees will fail uniformly over $\theta$ on certain data regions. 

\bibliographystyle{abbrvnat}
\bibliography{mybib}

\clearpage
\begin{center}
  \textbf{\large Supplementary Material}
\end{center}

\section{OMT-F}
The goal of OMT-F is to threshold the frequentist FDR at level $\alpha$ for all null-counts $j=1,\ldots,n$, while maximizing a frequentist notion of power. In our simulation we take this notion of power to be the expected number of true discoveries in a hypothesis configuration consisting of $j_0$ nulls, or $L=n-j_0$ non-nulls. We can write frequentist FDR in the same manner as in the main paper:
\begin{equation}
    \begin{split}
        F_j(K) = \int g_j(z) d_{j,K(z)}(z)dz
    \end{split}
\end{equation}
Similarly, we can denote the expected proportion of true discoveries in a configuration with $L$ non-nulls to be:
\begin{equation}
    \begin{split}
        \Pi_L(K) = \frac{1}{L}\int g_{j_0}(z) K(z)(1- d_{j_0, K(z)}(z))dz
    \end{split}
\end{equation}
To see this, define $\text{TD}(\theta,z)$ as the true discovery count given $\theta$ and $z$, and recognize that $\mathbb{E}[\text{TD}(\theta,z)| z, M(\theta)=j_0] = k(1-d_{j_0,k}(z))$, where $k$ refers to the number of rejections when we are rejecting the $k$ smallest local false discovery rates. We know that, for a configuration $\theta$ with $M(\theta)=j_0$ nulls:

\begin{equation}
    \begin{split}
        \Pi_L(K) &= \frac{1}{L}\mathbb{E}_\theta[\text{TD}(\theta,z)]\\
        &= \frac{1}{L} \int p(z|\theta) \text{TD}(\theta,z)dz\\
        &= \frac{1}{L}{n\choose j_0}^{-1} \sum_{\theta:M(\theta)=j_0} \int p(z|\theta)\text{TD}(\theta,z)dz\\
    \end{split}
\end{equation}
The third step is due to the fact that $p(z|\theta)$ is exchangeable (it is a product), and the fact that, since the rejection count $K(z)$ is permutation-invariant, the rejection set $R_{K(z)}$ consisting of the $K(z)$-smallest local false discovery rates is equivariant: $R(\sigma z) = \sigma R(z)$. Thus, for any permutation $\sigma$, we know that $p(\sigma z|\sigma \theta) = p(z|\theta)$, and $\text{TD}(\theta,z) = \text{TD}(\sigma \theta, \sigma z)$. Notice that ${n\choose j_0}^{-1}p(z|\theta) = g_{j_0}(z) \text{Pr}_\pi(\theta|z,M(\theta) = j_0)$ for some prior $\pi$. This is because $\text{Pr}_\pi(\theta|z,M = j_0) = p(z|\theta)/\sum_{\theta: M(\theta)=j_0} p(z|\theta)$. We may furthermore define, without reference to any specific prior, $g_{j_0}(z) := {n\choose j_0}^{-1}\sum_{\theta:M(\theta)=j_0} p(z|\theta)$. From this we can write $g_{j_0}(z) \cdot \text{Pr}_\pi(\theta|z, M(\theta)=j_0) = {n\choose j_0}^{-1} p(z|\theta)$. This implies that:
$$\Pi_L(K) = L^{-1} \int g_{j_0}(z) \sum_{\theta:M(\theta)=j_0} \text{Pr}_\pi(\theta|z,M(\theta)=j_0) \text{TD}(\theta,z)dz$$ 
This can equivalently be written as $L^{-1}\int g_{j_0}(z) \mathbb{E}[\text{TD}(\theta,z)| z, M(\theta)=j_0]$. Plugging in the expression for $\mathbb{E}[\text{TD}(\theta,z)|z, M(\theta)=j_0]$ and we have the desired expression.

With this we have that, for a configuration $\theta$ such that $n-M(\theta)=L$, our OMT-F optimization problem can be expressed as: 
\begin{equation}
    \begin{split}
        \max_{K}\int g_{j_0}(z) K(z)(1-d_{j_0,K(z)}(z))dz \text{ subject to }F_j(K(x))\leq \alpha
    \end{split}
\end{equation}
The solutions to this optimization problem can again be expressed in terms of a dual problem. Define $s_\lambda^R(z,k) = g_{j_0}(z) k(1-d_{j_0,k}(z)) - \sum_{j=1}^n \lambda_j g_j(z) d_{j,k}(z)$. Then the Lagrangian of the above optimization problem can be written as $\mathcal{L}(K,\lambda) = \alpha\sum_{j=1}^n \lambda_j + \int s_\lambda^{R}(z,K(z))dz$. From this the dual function can be written as:
\begin{equation}
    \begin{split}
        D^R(\lambda) = \max_K \mathcal{L}(K,\lambda) = \alpha\sum_{j=1}^n \lambda_j + \int \max_{0\leq k\leq n}s_\lambda^R(z,k)dz
    \end{split}
\end{equation}
It suffices to find a minimizer $\lambda^*$ of $D^R(\lambda)$. For this, we use a similar Monte Carlo proxy as what is used in the paper. Define the proposal density $q(z) = n^{-1}\sum_{j=1}^n g_j(z)$ and the importance sampling weights $w_s = 1/(N\cdot q(x_{(s)}))$, where $x_{(s)}\sim q(\cdot)$, $s=1,\ldots,N$. Then we can write:
\begin{equation}
    \begin{split}
        \hat{D}^R(\lambda) = \alpha\sum_{j=1}^n \lambda_j + \sum_{s=1}^N w_s \max_{0\leq k\leq n}s_\lambda^R(z,k) 
    \end{split}
\end{equation}
We can then run an off-the-shelf minimization algorithm (we use L-BFGS-B) in order to estimate $\lambda^*$. define $K_{\lambda^*}^R(z) = \text{arg max}_{0\leq k\leq n} s_{\lambda^*}^R(z,k)$ as the optimal rule. This particular approach assumes that a unique maximizer of $s_{\lambda^*}^R$ exists at almost every $z$; we conjecture that, in general, a solution to the optimization problem is characterized by the KKT (Karush-Kuhn-Tucker) conditions. 

For more details see the Rosset, Heller, Painsky, and Aharoni (2022) paper, \textit{Optimal and maximin procedures for multiple testing problems}. 

\section{Proofs}
\begin{theorem}[Characterization Theorem]\label{thm:characterizationsupp}
    A multiple testing procedure $\delta$ is bet-proof if and only if there exists a prior $\pi$ on $\Theta$ such that:
\begin{equation}\label{eq:SC}
\frac{1}{|R(z)|\vee1}\sum_{i\in R(z)}L_i^\pi(z)\leq \alpha\text{ for }m_\pi\text{-a.e. }z
\end{equation}
\end{theorem}
\begin{proof}
To see why this is the case, consider the following calculations:
\begin{equation}
    \begin{split}
        \sum_{\theta\in\Theta} \pi(\theta)G(\theta,\varphi) &= \sum_{\theta\in\Theta}\pi(\theta) \int \varphi(z)W(\theta,z)p(z|\theta)\nu(dz)\\ 
        &=\int \varphi(z)\sum_{\theta\in\Theta} \pi(\theta) W(\theta,z)p(z|\theta) \nu(dz)\\
        &= \int \varphi(z) \sum_{\theta\in\Theta}\pi(\theta)\frac{1}{|R(z)|\vee1}\sum_{i\in R(z)} [(1-\theta_i)-\alpha]p(z|\theta)\nu(dz)\\
        &= \int \varphi(z) \frac{1}{|R(z)|\vee1}\sum_{i\in R(z)}\sum_{\theta\in\Theta} \pi(\theta)p(z|\theta)[(1-\theta_i)-\alpha]\nu(dz)\\
        &= \int \varphi(z) \frac{1}{|R(z)|\vee1}\sum_{i\in |R(z)|}\bigg(\sum_{\theta\in\Theta}\pi(\theta)p(z|\theta)(1-\theta_i) - \alpha\sum_{\theta\in\Theta} \pi(\theta)p(z|\theta)\bigg)\nu(dz)\\
        &= \int \varphi(z) \frac{1}{|R(z)|\vee1}\sum_{i\in R(z)}\bigg(L_i^\pi(z) m_\pi(z) - \alpha m_\pi(z)\bigg)\nu(dz)\\
        &=\int \varphi(z) m_\pi(z) \underbrace{\frac{1}{|R(z)|\vee1}\sum_{i\in R(z)}\big(L_i^\pi(z)-\alpha\big)}_{\text{SC}^\pi(z)}\nu(dz)
    \end{split}
\end{equation}
If $\text{SC}^\pi(z)\leq 0$, then it follows that $\sum_{\theta}\pi(\theta)G(\theta,\varphi)\leq 0$ for all $\varphi$, and from this it follows that $\sup_\varphi \min_\theta G(\theta,\varphi)\leq 0$. Thus, the average local false discovery rate thresholding condition laid out above is sufficient for bet-proofness. The necessity proof is harder and relies on Sion's minimax theorem. To apply it, define $\Delta(\Theta)$ to be the $2^n-1$ degree simplex. We note that the mappings:
\begin{equation}
    \begin{split}
        \varphi \rightarrow \sum_{\theta\in\Theta}\pi(\theta)G(\theta,\varphi), \hspace{10pt} \pi\rightarrow\sum_{\pi\in\Delta(\Theta)}\pi(\theta)G(\theta,\varphi)
    \end{split}
\end{equation}
Are both linear and continuous. In particular, the first function is continuous and linear in the $\text{weak}^*$ topology, while the second is continuous and linear in Euclidian space. The simplex $\Delta(\Theta)$ is compact. Furthermore, we know that a minimizer $\pi^*$ of the function $\sup_\varphi\sum_{\theta} \pi(\theta)G(\theta,\varphi)$ exists because it is the pointwise suprema of a continuous function in $\pi$; as such, it is lower semicontinuous and achieves it minimum. Lastly, we note that the maximizing strategy over an integral is the one that sets to zero all negative components in the integrand. Now that we have the conditions to apply the minimax theorem, we proceed:
\begin{equation}\label{eq:backwards}
\begin{split}
    \sup_\varphi\min_{\theta\in\Theta}G(\theta,\varphi) &= \sup_\varphi \min_{\pi\in\Delta(\Theta)}\sum_{\theta\in\Theta} \pi(\theta)G(\theta,\varphi)\\
    &= \min_{\pi\in\Delta(\Theta)}\sup_\varphi\sum_{\theta\in\Theta}\pi(\theta)G(\theta,\varphi)\\
    &= \sup_\varphi \sum_{\theta\in\Theta} \pi^*(\theta)G(\theta,\varphi)\\
    &= \sup_{\varphi}\int \varphi(z) m_{\pi^*}(z)\frac{1}{|R(z)|\vee1}\sum_{i\in R(z)} \Big(L_i^{\pi^*}(z) - \alpha\Big)\nu(dz)\\
    &= \int m_{\pi^*}(z) \bigg[\frac{1}{|R(z)|\vee1}\sum_{i\in R(z)} \Big(L_i^{\pi^*}(z) - \alpha\Big)\bigg]^+ \nu(dz)\leq 0
\end{split}
\end{equation}
We use the notational convention $[t]^+ := \max(0,t)$. Since $m_{\pi^*}(z)$ is a density and is thus nonnegative, this final inequality implies that $\text{SC}^{\pi^*}(z)\leq 0$ for $m_{\pi^*}$-a.e. $z$, thus implying that inequality \ref{eq:SC} holds. From this we have equivalence. 
\end{proof}

\begin{lemma}[Evil Sets]\label{lem:evilsetssupp}
    Suppose $p(z|\theta)$ is a density with respect to a nonatomic measure. Then a multiple testing procedure $\delta$ is not bet-proof if and only if there exists an \textit{evil set} $Z_b\subset \mathcal{Z}$ with $\text{Pr}_\theta(Z_b)>0$ for all $\theta$ such that:
    \begin{equation}
        \begin{split}
            \mathbb{E}_\theta[\text{FDP}(\theta,z)|z\in Z_b]>\alpha \text{ for all }\theta\in\Theta
        \end{split}
    \end{equation}
\end{lemma}
\begin{proof}
We begin with the forward direction. Suppose a multiple testing procedure $\delta$ is not bet-proof. Then there is a betting strategy $\varphi_0$ such that $G(\theta, \varphi_0)>0$ for all $\theta\in\Theta$. Since $\Theta$ is finite, we may write:
\begin{equation}
    \begin{split}
        \min_{\theta\in\Theta}G(\theta,\varphi_0)>0
    \end{split}
\end{equation}
Define the functions $g_\theta(z) = p_\theta(z)(\text{FDP}_n(\theta,z)-\alpha)\mathbbm{1}\{R(z)\neq \emptyset\}$. Since $|\text{FDP}_n(\theta,z)-\alpha|\leq1$, it follows that each of these $2^{n}-1$ functions are $L_1$. Lyapunov's convexity theorem tells us that, for $\mu$-nonatomic and $g_1,\ldots,g_k \in L_1(\mu)$, for every measurable $\varphi:\mathcal{Z}\rightarrow[0,1]$, there is a measurable set $A$ that satisfies:
\begin{equation}
    \begin{split}
        \int_A g_jd\mu = \int \varphi g_j d\mu \text{ for every }j=1,\ldots,k
    \end{split}
\end{equation}
Applying this with $g_\theta$ and $\varphi_0$, we have that there exists a set---let us denote it as $H_b$---that satisfies:
\begin{equation}\label{eq:lyapunov}
    \begin{split}
        \int_{H_b} g_\theta d\mu = \int \varphi_0 g_\theta d\mu \text{ for all }\theta\in\Theta
    \end{split}
\end{equation}
We can equivalently write, for $g_\theta' = p_\theta(z)(\text{FDP}_n(\theta,z)-\alpha)$, that:
\begin{equation}\label{eq:lyapunovalt}
    \begin{split}
        \int_{H_b\cap \{R(z)\neq \emptyset\}}g_\theta'd\mu =\int_{H_b} g_\theta d\mu
    \end{split}
\end{equation}
Notice that the left hand side of Equation \ref{eq:lyapunov} is equal precisely to $G(\theta, \mathbbm{1}\{H_b\})$, while the right hand side is equal to $G(\theta, \varphi_0)>0$. Then we know that $G(\theta, \mathbbm{1}\{H_b\}) = G(\theta, \varphi_0)>0$. Define $Z_b = H_b\cap \{R(z)\neq \emptyset\}$. Equation \ref{eq:lyapunovalt} then tells us that $G(\theta, \mathbbm{1}\{H_b\}) = \mathbb{E}_\theta[\mathbbm{1}\{Z_b\} (\text{FDP}_n(\theta,z)-\alpha)]$. Since $G(\theta, \mathbbm{1}\{H_b\})>0$, we have that: 
\begin{equation}
\begin{split}
\mathbb{E}_\theta[\mathbbm{1}\{Z_b\} (\text{FDP}_n(\theta,z)-\alpha)] &= \text{Pr}_\theta(Z_b)\mathbb{E}_\theta[\text{FDP}_n(\theta,z) - \alpha|Z_b]\\
\Rightarrow  \mathbb{E}_\theta[\text{FDP}_n(\theta,z)|Z_b]&>\alpha
\end{split}
\end{equation}
This follows from the fact that $\text{Pr}_\theta(Z_b)>0$ (otherwise the term $G(\theta,\mathbbm{1}\{H_b\})$, equal to $\mathbb{E}_\theta[\mathbbm{1}\{Z_b\} (\text{FDP}_n(\theta,z)-\alpha)]$, would be equal to zero, which cannot happen). The converse is simpler: given an evil set $Z_b$, simply define our rejection rule as $\varphi(z) = \mathbbm{1}\{z\in Z_b\}$. Notice that $(\text{FDP}_n(\theta,z) - \alpha)\mathbbm{1}\{R(z)\neq\emptyset\} = (\text{FDP}_n(\theta,z)-\alpha) + \alpha\mathbbm{1}\{R(z)=\emptyset\}$. Then $G(\theta,\varphi) = \mathbb{E}[\mathbbm{1}\{z\in Z_b\}(\text{FDP}_n(\theta,z) - \alpha)]+\alpha\text{Pr}_\theta(Z_b\cap\{R(z)=\emptyset\})$. This bounded from below by $\text{Pr}_\theta(Z_b) \cdot\mathbb{E}_\theta[\text{FDP}_n(\theta,z) -\alpha|z\in Z_b]$, which we know from the definition of an evil set to be positive for all $\theta\in\Theta$. 
\end{proof}

\begin{lemma}[Likelihood Ratio Ranking]\label{lem:ratiorankingsupp}
Let us define $S$ to be any set of null indices. We define the elementary symmetric polynomial $e_j(r)$ to be $e_j(r):= \sum_{S:|S|=j}\prod_{i\in S}r_i$, which is simple to compute. Writing $e_j(r_{-i}):=\sum_{S:|S|=j, i\notin S} \prod_{s\in S}r_s$, $\ell_{j,i}(z)$ can be expressed as:
\begin{equation}
    \begin{split}
        \ell_{j,i}(z)&= \frac{r_i e_{j-1}(r_{-i})}{e_j(r)}
    \end{split}
\end{equation}
Consequently, we have that $r_i<r_l$ implies that $L_i^\pi (z)< L_l^\pi(z)$ and $\ell_{j,i}(z) < \ell_{j,l}(z)$ for all $1\leq j\leq n-1$.
\end{lemma}

\begin{proof}
    To see this, let us define $r_i = f_0(z_i)/f_1(z_i)$ to be the $i$th observed likelihood ratio and $S$ to be any set of null indices. We define the elementary symmetric polynomial $e_j(r)$ as the solution to the following expression:
\begin{equation}
    \begin{split}
        \prod_{i=1}^n (1+r_i t)
    \end{split} = \sum_{j=0}^n e_j(r) t^j, \hspace{5pt} \Rightarrow e_j(r) = \sum_{|S|=j}\prod_{i\in S} r_i, \hspace{5pt}
\end{equation}
We may write $e_j(r_{-i})$ to be $e_j(r)$ with $r_i$ left out. Now notice that if we fix a null set $S$, its likelihood is going to be $\prod_{i\in S}f_0(z_i)\prod_{i\notin S}f_1(z_i) = \prod_{i=1}^n f_1(z_i)\prod_{i\in S} r_i$. From this we may write $g_j(z)$ in terms of $e_j(r)$ in the following manner:
\begin{equation}
    \begin{split}
        g_j(z) = {n\choose j}^{-1}\sum_{|S|=j} p(z|\theta) = {n\choose j}^{-1}\sum_{|S|=j}\prod_{i=1}^n f_1(z_i) \prod_{i\in S}r_i = {n\choose j}^{-1} \prod_{i=1}^n f_1(z_i) e_j(r)
    \end{split}
\end{equation}
We can also write:
\begin{equation}
    \begin{split}
        \text{Pr}_\pi(S|z, M(\theta)=j) &= \frac{{n\choose j}^{-1} \prod_{i=1}^n f_1(z_i) \prod_{s\in S} r_s}{\sum_{|S'|=j} {n\choose j}^{-1} \prod_{i=1}^n f_1(z_i) \prod_{s\in S'}r_s}\\
        &= \frac{\prod_{s\in S} r_s}{\sum_{|S'|=j} \prod_{s\in S'}r_s}
    \end{split}
\end{equation}
$\ell_{j,i}(z)$ can then be expressed as:
\begin{equation}
    \begin{split}
        \ell_{j,i}(z) &= \sum_{|S|=j, S\ni i}\text{Pr}_\pi(S|z, M(\theta)=j)\\ &= \frac{\sum_{|S|=j, S\ni i} \prod_{s\in S} r_s}{\sum_{|S|=j}\prod_{s\in S} r_s}\\
        &= \frac{r_i e_{j-1}(r_{-i})}{e_j(r)}
    \end{split}
\end{equation}
Notice that $\ell_{j,i}(z) - \ell_{j,l}(z) = (r_i - r_l)e_{j-1}(r_{-i, -l})/ e_j(r)$. $e_j(r)>0$ and $e_{j-1}(r_{-i,-l})>0$ for $1\leq j\leq n-1$ (see below). Positivity of $r_i$ then gives strict ordering; $r_i<r_l$ implies that $\ell_{j,i}(z)<\ell_{j,l}(z)$ for all $1\leq j\leq n-1$.

    \begin{equation}
        \begin{split}
L_i^\pi(z) - L_l^\pi(z) &= \sum_{j=1}^n \text{Pr}(M(\theta)=j|z)(\ell_{j,i}(z) - \ell_{j,l}(z))\\
&= (r_i-r_l)\underbrace{\sum_{j=1}^n \text{Pr}(M(\theta)=j|z) \frac{e_{j-1}(r_{-i,-l})}{e_j(r)}}_{C(z)}
        \end{split}
    \end{equation}
If $C(z)>0$, then strict ordering holds: $r_i<r_l\Rightarrow L_i^\pi(z)<L_l^\pi(z)$.  So take a closer look at $C(z)$; we know that $e_{j-1}(r_{-i,-l})>0$ for $1\leq j\leq n-1$. To see this, note that:
\begin{equation}
    \begin{split}
        e_{j-1}(r_{-i,-l}) = &\sum_{S\subseteq[n] \backslash\{i,l\}, |S|=j-1} \prod_{s\in S} r_s 
    \end{split}
\end{equation}
We know that $r_s>0$, and that so long as $0\leq j-1\leq n-2$ (i.e. $1\leq j\leq n-1$), a subset of size $j-1$ exists; in these cases the sum contains ${n-2\choose j-1}$ terms. A sum of at least one positive term, and no negative terms, is positive. Hence $e_{j-1}(r_{-i,-l})>0$ for $1\leq j\leq n-1$. Furthermore, note that $e_j(r)>0$ for all $j$, and that $\text{Pr}(M(\theta)=j|z) = w_jg_j(z)/m_\pi(z)>0$ if and only if $w_j>0$; it follows that $w_j>0$ for some $1\leq j\leq n-1$ implies positivity of $C(z)$. The desired result then follows.
\end{proof}

\begin{theorem}[FDR Representation]\label{thm:errorratessupp}
Define $A_k:=\{z: K(z)\geq k\}$ and $b_{j,k} = g_j(z)(d_{j,k}(z) - d_{j,k-1}(z))$. Let $B_j$ be a measure over the augmented space $\mathcal{Z}\times \{1,\ldots,n\}$ with density $b_{j,k}$ and denote $\Gamma_K:=\{(z,k): k\leq K(z)\}$. For permutation-invariant $K(z)$, the expected false discovery proportion under any configuration of hypothesis labels, $\theta$, can be expressed in the following equivalent ways:
\begin{equation}
    \begin{split}
        \text{FDR}_\theta(R_{K(z)}) &= \int g_j(z) d_{j,K(z)}(z)dz ; \hspace{10pt} M(\theta)=j\\
        &= \sum_{k=1}^n \int_{A_k} b_{j,k}(z)dz\\
        &= B_j(\Gamma_K)
    \end{split}
\end{equation}
Lastly, if $K_1(z)\leq K_2(z)$ pointwise in $z$, and both $K_1$ and $K_2$ are permutation-invariant, then $\text{FDR}_\theta (R_{K_1})\leq \text{FDR}_\theta(R_{K_2})$ for every $\theta\in\Theta$. 
\end{theorem}

\begin{proof}
    We note that, since $K(z)$ is permutation-invariant and $R_{K(z)}(z)$ denotes the rejection set consisting of the smallest local false discovery rates, $R_{K(z)}(z)$ is also equivariant. From this we have:
    \begin{equation}
        \begin{split}
            \text{FDR}_\theta(R_{K(z)}(z)) &= \int \text{FDP}_n(\theta, z)p(z|\theta)dz\\
            &= {n\choose j}^{-1}\sum_{\theta:M(\theta)=j}\int \text{FDP}_n(\theta,z)p(z|\theta)dz\\
            &= \int {n\choose j}^{-1}\sum_{\theta:M(\theta)=j} p(z|\theta)\text{FDP}_n(\theta,z)dz \\
            &= \int g_j(z) \sum_{\theta:M(\theta)=j} \text{Pr}_\pi(\theta|z,M(\theta)=j)\text{FDP}_n(\theta,z)dz\\
            &= \int g_j(z) d_{j,K(z)}(z)dz
        \end{split}
    \end{equation}
    The second equality is due to the equivariance of $R(z)$ and invariance of $p(z|\theta)$. The fourth equality is because of the simple identity:
    \begin{equation}
    {n\choose j}^{-1}p(z|\theta) = g_j(z) \frac{p(z|\theta)}{\sum_{\theta:M(\theta)=j} p(z|\theta)}=: g_j(z) \text{Pr}_\pi(\theta|z, M(\theta)=j)
    \end{equation}
    This gives us the first expression for frequentist error rate. For the measure expression, it suffices to recognize that $d_{j,k}(z) = \sum_{i=1}^{k} (d_{j,i}(z) - d_{j,i-1}(z))$. Then we can write:
    \begin{equation}
        \begin{split}
            \int g_j(z) d_{j,K(z)}(z)dz &= \int g_j(z) \sum_{k=1}^{K(z)} (d_{j, i}(z) - d_{j,i-1}(z))dz\\
            &= \int g_j(z) \sum_{k=1}^n (d_{j,i}(z) - d_{j,i-1}(z))\mathbbm{1}_{A_k}dz\\
            &= \sum_{k=1}^n\int_{A_k} b_{j,k}(z)dz\\
            &= B_j(\Gamma_K)
        \end{split}
    \end{equation}
    To show that if $K_1(z)\leq K_2(z)$ pointwise in $z$, then $\text{FDR}_\theta(R_{K_1}(z))\leq \text{FDR}_\theta(R_{K_2}(z))$, it suffices to recognize that $d_{j,k}(z)$ is monotone in $k$. 
\end{proof}

\begin{theorem}[Strong Duality]\label{thm:strongdualitysupp}
    With $f_0, f_1$ having Lebesgue densities, so long as $\alpha>0$, it is the case that an optimal solution to (11) exists and a minimizer $\lambda^*$ of $D(\lambda)$ exists. Furthermore, $V^*:= \sup\{\int m_\pi(z)u_{K(z)}(z)dz: K(z) \text{ is feasible}\}$ satisfies $V^* = D(\lambda^*)$. With this, a rule $K^*(z)$ satisfies (11) if and only if it is feasible, $\sum_{j=1}^n \lambda_j^* (\alpha- F_j(K^*(z)))=0$, and $s_{\lambda^*}(z,K^*(z)) = \max_{0\leq k\leq K_B(z)}s_{\lambda^*}(z,k)$ for almost every $z$.
\end{theorem}

\begin{proof}

This proof is long and quite involved. To help guide the reader, we provide an outline of  the steps of the proof.

\begin{itemize}
    \item (Lemma \ref{lem:weakfeasibility}) We first prove that, among randomized decision rules that may or may not be symmetric, strong duality holds. That is, if we define $V^*:=\sup\{ \int m_\pi(z) u_{K(z)}(z)dz: K(z) \text{ is randomized, not necessarily symmetric, and satisfies } F_j(K(z))\leq \alpha \forall j\}$, there is a minimizing $\lambda^*$ such that $D(\lambda^*) = V^*$. Given that $V^* = D(\lambda^*)$, one can show that the KKT conditions are equivalent to satisfaction of the optimization problem. This is accomplished through the algebraic identity $\int m_\pi(z) u_{K^*(z)}(z)dz = D(\lambda^*) - \mathcal{A} - \mathcal{B}$, where $\mathcal{A}:= \sum_j \lambda_j^*(\alpha - \text{FDR}_j(K^*(z)))$ and $\mathcal{B}:= \int [\max_{0\leq k\leq K_B(z)} s_{\lambda^*}(z,k) - s_{\lambda^*}(z,K^*(z))]dz$. 
    \item (Lemma \ref{lem:conditionalstatement}) We show that it suffices to show that $V^*_{\text{det}} = V^*$ to show strong duality, where $V^*_{\text{det}}$ is the maximum power among all deterministic feasible rejection rules. 
    \item (Lemma \ref{lem:symlemma}) We show that for every randomized rejection rule, one can find a randomized symmetric rejection rule with the same error rate curve and power; as such, strong duality holds for randomized, symmetric rejection rules.
    \item (Lemma \ref{lem:deterministic}) We show for every weakly feasible rejection rule, one can find a deterministic symmetric rejection rule with the same error rate curve and power; furthermore, $V^*_{\text{det}} = V^*$. As such, strong duality holds for deterministic, symmetric rejection rules via Lemma \ref{lem:conditionalstatement}, and this gives equivalence between satisfaction of the optima and the KKT conditions. This is accomplished via an extreme point argument: we show that, for every randomized weakly feasible rejection rule $q$, the set of randomized rejection rules that match the symmetrization of $q$ in power and error rate curve forms a nonempty, convex, and compact set. It therefore admits an extreme point that cannot be written as a convex combination of the other points in the set. We argue that this extreme point must be deterministic via a contradiction argument, which therefore gives the desired result. 
    \item (Lemma \ref{lem:existence}) We show that a power-optimal randomized symmetric rejection rule must necessarily exist, and then argue through Lemma \ref{lem:deterministic} that we can find a deterministic rejection rule with the same power as the power-optimal randomized decision rule; as such, a power-optimal deterministic decision rule must exist. 
\end{itemize}

\begin{lemma}\label{lem:weakfeasibility}
    Define ``weak feasibility'' to refer to the properties of feasibility, excluding the condition that $K(z)$ is symmetric, and let $q_k(z)$ refer to the probabilities associated with decision $k$ for a randomized rejection rule. Then a minimizer $\lambda^*$ of $D(\lambda)$ exists, and $V^*:=\sup\{\int m_\pi(z) \sum_k q_k(z) u_k(z) dz; \{q_k\}_{k=0}^n \text{ is weakly feasible}\}$ satisfies $D(\lambda^*) = V^*$. Furthermore, a randomized rejection $K^*(z)$ rule satisfies power-optimality subject to weak feasibility if and only if it satisfies $\sum_{j=1}^n \lambda_j^* (\alpha - F_j(K^*(z))) =0$, $K^*(z) \in \text{arg max}_{0\leq k\leq K_B(z)} s_{\lambda^*}(z,k)$, and $K^*(z)$, and weak feasibility.
\end{lemma}

\begin{proof}
    Let $q$ be a randomized decision rule with data-dependent probabilities $q_k(z)$ such that $q_k(z)=0$ for $k>K_B(z)$. A deterministic rejection rule is covered by this via the choice $q_{K(z)}(z) = 1$ Define $\text{obj}(q) = \int m_\pi(z) \sum_k q_k(z) u_k(z) dz$, $F_j(q) = \int g_j(z) \sum_k q_k(z)d_{j,k}(z)dz$, and $V^* = \sup\{\text{obj}(q):q\text{ is weakly feasible}\}$. For now disregard symmetry, so calling a randomized rule $q$ ``weakly feasible'' means that it satisfies (1) $q_k(z)=0, k>K_B(z)$ and (2) $F_j(q)\leq \alpha$ for all $j$. Notably, it does not need to satisfy symmetry. Define the quantities $s_\lambda(z,k)$ and $D(\lambda)$ in the same manner as before. To keep track of randomization, however, we define the Lagrangian as:
    \begin{equation}
        \begin{split}
            \text{obj}(q) - \sum_j \lambda_j(F_j(q) - \alpha) = \alpha\sum_j \lambda_j + \int \sum_k q_k(z) s_\lambda(z,k)dz
        \end{split}
    \end{equation}
Let us define the three sets:
    \begin{equation}
        \begin{split}
        Q_B &= \bigg\{q:q_k(z)\geq 0, \sum_{k=0}^n q_k(z) = 1, q_k(z)=0 \text{ for }k>K_B(z)\bigg\}\\
            C &= \bigg\{(F_1(q)-\alpha, F_2(q)-\alpha,\ldots,F_n(q)-\alpha, \text{obj}(q)): q\in Q_B\bigg\}\\
            B&= \bigg\{ (z_1,z_2,\ldots,z_n, w): z_j\leq 0 \text{ for all }j, w> V^*\bigg\}
        \end{split}
    \end{equation}
    The sets $C$ and $B$ are convex and nonempty. In particular, $Q_B$ is nonempty because the randomized rule that sets $q_0=1$ is always included inside it. Furthermore, we know that the two sets $C$ and $B$ are disjoint since $w>V^*$; if a rule $q\in Q_B$ exhibits a point $(F_1(q)-\alpha,\ldots,F_n(q)-\alpha, \text{obj}(q))$ lying in $C$ and $B$, then since $z_j\leq 0$ it must be weakly feasible, so $\text{obj}(q)\leq V^*$, which the condition $w>V^*$ contradicts. The separating hyperplane theorem gives us, for values $a_1,\ldots,a_n, c$, not all zero:
    \begin{equation}\label{eq:hyperplane}
        \begin{split}
            \sum_j a_j z_j + cw \leq \sum_j a_jz_j' + cw' \text{ for all }(z,w)\in C, (z',w')\in B
        \end{split}
    \end{equation}
    Suppose $a_j>0$. Fix all coordinates of $(z',w')\in B$ with the exception of $z_j'$, and let $z_j'\rightarrow-\infty$. The point stays in $B$, but the right hand side of Equation (\ref{eq:hyperplane}) goes to $-\infty$. Since the above inequality should hold for all $(z,w)\in C$, this is a contradiction. So $a_j\leq 0$. Now suppose that $c<0$. Then let $w'\rightarrow\infty$. With this, the right hand side goes to $-\infty$. So we have $c\geq 0$. Now define $\lambda_j = -a_j$. Then we have:
    \begin{equation}\label{eq:bound1}
        \begin{split}
            -\sum_j \lambda_j z_j + cw\leq -\sum_j \lambda_j z_j' + cw'; \lambda_j\geq 0
        \end{split}
    \end{equation}
    We know that $-\lambda_j z_j'\geq 0$ since $\lambda_j\geq 0$. Also, $cw'\geq cV^*$ by definition of $B$ and positivity of $c$. So we know that:
    \begin{equation}\label{eq:(28)}
        \begin{split}
            -\sum_j \lambda_j z_j' + cw' \geq cV^*
        \end{split}
    \end{equation}
    Take $z'=(0,\ldots,0)$ and let $w' = V^*+\epsilon$ for any $\epsilon>0$. These are all in $B$. The left hand side of Equation (\ref{eq:(28)}) is now $cV^* +c\epsilon\downarrow cV^*$ as $\epsilon\downarrow 0$. So we now know that $\inf_{(z',w')\in B}(-\sum_j \lambda_jz_j' + cw') = cV^*$. Equation (\ref{eq:bound1}) then holds with the right hand side replaced by its infimum:
    \begin{equation}
        \begin{split}
            -\sum_j \lambda_j z_j + cw\leq cV^*
        \end{split}
    \end{equation}
    Plugging in definitions, this gives us:
    \begin{equation}\label{eq:dividable}
        \begin{split}
            c\cdot\text{obj}(q) - \sum_j \lambda_j (F_j(q) - \alpha) \leq cV^*
        \end{split}
    \end{equation}
    Apply the null rejection rule, $K=0$. Then nothing is rejected, $\text{obj}(q) = 0$, and we are left with:
    \begin{equation}
        \begin{split}
            \alpha\sum_j \lambda_j \leq cV^*
        \end{split}
    \end{equation}
    Suppose $c=0$. Then $\alpha\sum\lambda_j \leq 0$. But $\alpha>0$ and $\lambda_j\geq 0$. So it must be the case that $\lambda_1,\ldots,\lambda_n = 0$, which implies that $a_j = 0$ and $c = 0$. But this contradicts the separating hyperplane theorem, which states that at least one of the values $(a_1,\ldots,a_n, c)$ must be positive. Thus, $c>0$. From this we may divide (\ref{eq:dividable}) by $c$ and take $\lambda_j^* = \lambda_j/c$:
    \begin{equation}
        \begin{split}
            \text{obj}(q) - \sum_j \lambda_j/c \cdot (F_j(q)-\alpha)&\leq V^*\\
            \text{obj}(q) - \sum_j \lambda^*_j (F_j(q)-\alpha)&\leq V^*\\
            \alpha\sum_j \lambda_j^* + \int \sum_k q_k(z) s_{\lambda^*}(z,k)dz &\leq V^*
        \end{split}
    \end{equation}
    We may choose $q_k$ such that the left hand side is equal precisely to $D(\lambda^*)$. To explicitly construct this, let us define $k^*(z)$ to be the smallest $k\in\{0,\ldots,K_B(z)\}$ that maximizes $s_{\lambda^*}(z,k)$. Define $q$ as $q_{k^*(z)}(z) = 1$ and $q_k(z) = 0$ for $k\neq k^*(z)$. Thus, we have $D(\lambda^*)\leq V^* \leq D(\lambda)$ for all $\lambda\geq 0$. Letting $\lambda = \lambda^*$ gives us $D(\lambda^*) = V^*$. Choosing any other value of $\lambda\geq 0$ shows that $\lambda^*$ is a minimizer of $D(\lambda)$. 

    For the remainder of the this section of the proof, consider a rejection rule characterized by $K^*(z)$. This can be randomized or deterministic; in either case, suppress the $q_k(z)$ notation. Defining:
    \begin{equation}
        \begin{split}
            \mathcal{A} = \sum_j \lambda_j^* (\alpha - F_j(K^*(z))), \hspace{10pt} \mathcal{B} = \int \bigg[\max_{0\leq k\leq K_B(z)} s_{\lambda^*}(z,k) - s_{\lambda^*}(x,K^*(z))\bigg]dx
        \end{split}
    \end{equation}
    We note that $\text{obj}(K^*(z)) = \int m_\pi(z)u_{K^*(z)}dz=D(\lambda^*) -\mathcal{A}-\mathcal{B} = V^* - \mathcal{A}-\mathcal{B}$. This is an algebraic identity:
    \begin{equation}
        \begin{split}
            \alpha\sum_{j=1}^n \lambda_j^*& + \int \max_{0\leq k\leq K_B(z)}s_{\lambda^*}(z,k)dz - \alpha\sum_{j=1}^n \lambda_j^* + \sum_{j=1}^n \lambda_j^* F_j(K^*(z))\\
            &- \int \bigg[\max_{0\leq k\leq K_B(z)}s_{\lambda^*}(z,k) - s_{\lambda^*}(z,K^*(z))\bigg]dz\\
            &= \sum_{j=1}^n \lambda_j^* F_j(K^*(z)) + \int s_{\lambda^*}(z,K^*(z))dz\\
            &= \sum_{j=1}^n \lambda_j^* F_j(K^*(z)) + \int m_\pi(z) u_{K^*(z)}(z)  - \sum_{j=1}^n \lambda_j^* g_j(z) d_{j,K^*(z)}(z)dz\\
            &= \sum_{j=1}^n \lambda_j^* F_j(K^*(z)) - \sum_{j=1}^n \lambda_j^* F_j(K^*(z)) + \text{obj}(K^*(z))\\
            &= \text{obj}(K^*(z))
        \end{split}
    \end{equation}
    Notice that if $K^*(z)\leq K_B(z)$, then $\mathcal{B}\geq 0$, since the integrand is greater than or equal to $0$ for almost every $z$. Furthermore, if $K^*$ is weakly feasible, then $\mathcal{A}\geq 0$. 

    Suppose $K^*$ were power-optimal among weakly feasible rejection rules. Then $K^*$ is weakly feasible and, furthermore, we know that $\mathcal{A}+\mathcal{B} = V^* - \text{obj}(K^*)=0$. Both $\mathcal{A}$ and $\mathcal{B}$ are then equal to zero. $\mathcal{A}=0$ gives us $\sum_j \lambda_j^* (\alpha- F_j(K^*(z)))=0$, as desired. The integrand of $\mathcal{B}$ is nonnegative and integrates to zero, so it must be zero almost everywhere; that is, $K^*(z)$ is a maximizer of $s_{\lambda^*}$. Now suppose that we had that $K^*(z)$ was weakly feasible, $\mathcal{A}=0$, and $K^*(z)$ is a maximizer of $s_{\lambda^*}$. Then $\mathcal{A}$ and $\mathcal{B}$ are both equal to zero, which gives us $\text{obj}(K^*(z)) = V^*$. 
\end{proof}
    \begin{lemma}\label{lem:conditionalstatement}
        Define the quantity:
        \begin{equation}
            \begin{split}
          V^*_{\text{det}} &:= \sup\bigg\{\int m_\pi(z) u_{K(z)}(z)dz, K(z)\text{ is deterministic, feasible}\bigg\}
            \end{split}
        \end{equation}
        If $V^*_{\text{det}} = V^*$, then $V^*_{\text{det}}$ satisfies $D(\lambda^*) = V^*_{\text{det}}$, and a deterministic rule $K^*(z)$ satisfies power-optimality subject to feasibility if and only if $\sum_{j=1}^n \lambda_j^*(\alpha-F_j(K^*(z)))=0$ and $K^*(z) \in\text{arg max}_{0\leq k\leq K_B(z)} s_{\lambda^*}(z,k)$, and $K^*(z)$ is feasible. 
    \end{lemma}
\begin{proof}
The identity $\text{obj}(K^*(z)) = V^* - \mathcal{A}-\mathcal{B}$ gives us $V^* - \text{obj}(K^*(z)) = \mathcal{A}+\mathcal{B}$. If $V^*_{\text{det}}  = V^*$, then we know that a rule $K^*(z)$ that achieves power-optimality among deterministic feasible rejection rules (our target) satisfies $\text{obj}(K^*(z)) = V^*_{\text{det}} = V^* \Rightarrow \mathcal{A}+\mathcal{B}=V^* - \text{obj}(K^*(z)) = 0$. Since deterministic feasibility implies weak feasibility, this means that $\mathcal{A}\geq 0$ and $\mathcal{B}\geq 0$. $\mathcal{A}=0$ gives $\sum_{j=1}^n \lambda_j^* (\alpha - F_j(K^*(z)))=0$ and $\mathcal{B}=0$ tells us that $K^*(z)$ achieves the maxima over $s_{\lambda^*}(z,k)$ for $0\leq k\leq K_B(z)$. Feasibility holds trivially. The other direction gives us $\mathcal{A}=0$ and $\mathcal{B}=0$, and feasibility holds by definition. 
\end{proof}
\begin{lemma}\label{lem:symlemma}
    Define $V^*_{\text{sym}}$ in the following manner:
    \begin{equation}
        \begin{split}
            V^*_{\text{sym}}:=\sup\bigg\{ \int m_\pi(z) \sum_k q_k(z) u_k(z) dz: q\text{ is feasible (weakly feasible and symmetric)}\bigg\}
        \end{split}
    \end{equation}
    then $V^*_{\text{sym}} = V^*$. In particular, if $q$ is any randomized rejection rule and $\bar{q}:= n!^{-1}\sum_{\sigma}q(\sigma z)$ is its symmetrization, then $\Phi(q) = \Phi(\bar{q})$. 
\end{lemma}
\begin{proof}
Suppose $f_0$ and $f_1$ have Lebesgue densities. Define:
    \begin{equation}
        \begin{split}
            \varphi_k := (g_1(z)d_{1,k}(z),\ldots,g_n(z) d_{n,k}(z), m_\pi(z) u_k(z))\in \mathbb{R}^{n+1}
        \end{split}
    \end{equation} 
Each coordinate is integrable. For a randomized rule $q$, also define:
    \begin{equation}
        \begin{split}
            \Phi(q) = \int \sum_k q_k(z) \varphi_k(z) dz = ( F_1(q),\ldots,F_n(q), \text{obj}(q))
        \end{split}
    \end{equation}
    So $\Phi(q)$ lists the power and all $n$ relevant error rates. Two rules with the same value of $\Phi$ are indistinguishable in the optimization problem. Furthermore, for any randomized rule $q$, denote its symmetrization to be $\bar{q}(z) = n!^{-1} \sum_\sigma q(\sigma z)$. The rule $\bar{q}$ is a valid randomized rule, is symmetric, and $\bar{q}_k(z)=0$ for all $k>K_B(z)$. Furthermore, we have that $\Phi(\bar{q}) = \Phi(q)$:
    \begin{equation}
        \begin{split}
            \Phi(\bar{q})&= \int \sum_{k=0}^n \bar{q}_k(z)\varphi_k(z)dz\\
            &= \int \sum_{k=0}^n \bigg[ \frac{1}{n!} \sum_\sigma q_k(\sigma z)\bigg] \varphi_k(z)dz\\
            &= \frac{1}{n!}\sum_\sigma\sum_{k=0}^n \int q_k(\sigma z)\varphi_k(z)dz\\
            &= \frac{1}{n!} \sum_\sigma \sum_{k=0}^n \int q_k(y) \varphi_k(\sigma^{-1}\circ y)dy\\
            &= \frac{1}{n!}\sum_\sigma \sum_{k=0}^n \int q_k(y) \varphi_k(y)dy\\
            &= \frac{1}{n!}\sum_\sigma \Phi(q)\\
            &= \Phi(q)
        \end{split}
    \end{equation}
    This holds true because $\varphi_k$ is symmetric; $m_\pi$ and $g_j$ are symmetric because the prior is exchangeable and the likelihood is a product, and $u_k, d_{j,k}$, and $K_B$ depend on $z$ only through the sorted local false discovery rates, and these are unchanged when $z$ is perturbed. It follows from this that $\bar{q}$ is weakly feasible whenever $q$ is, with the same power. Defining:
    \begin{equation}
        \begin{split}
            V_{\text{sym}}^*:=\sup\bigg\{\int m_\pi(z) \sum_k q_k(z) u_k(z) dz: q\text{ is feasible (weakly feasible and symmetric)}\bigg\}
        \end{split}
    \end{equation}
    We have that $V_{\text{sym}}^* = V^*$. That is, the optimal value $V^*$ is unchanged over randomized feasible rules as over randomized weakly-feasible rules. The argument presented above in Lemma \ref{lem:weakfeasibility} then holds when restricting to symmetric rules.
\end{proof}

    \begin{lemma}\label{lem:deterministic}
        For any weakly feasible randomized rule $q$, there is a deterministic, symmetric rule $K(z)$ such that $\Phi(q(z)) = \Phi(K(z))$. Consequently, $V^* = V^*_{\text{det}}$.
    \end{lemma}

\begin{proof}
    \textbf{We begin by showing that, for a weakly feasible randomized rule $q$, there exists a deterministic symmetric rule $K(z)$ such that $\Phi(q(z)) = \Phi(K(z))$}. We note that since $\varphi_k$ is a symmetric function for every $k$, it follows that, for any symmetric randomized rule $q$, the function $h = \sum_k q_k \varphi_k$ is also a symmetric function. Define the cone $Z_< := \{z: z_1<z_2<\ldots<z_n\}$, and notice that, because of the symmetry of $h$, we have $\int_{\mathbb{R}^n} h(z) dz = n! \int_{Z_<} h(z)dz$. It follows that $\Phi(q) = n!\Phi_< (q)$, where we define:
    \begin{equation}
        \begin{split}
            \Phi_<(q) := \int_{Z_<} \sum_k q_k(z) \varphi_k(z)dz
        \end{split}
    \end{equation}
    \textbf{It therefore suffices to analyze the behavior of a rule over the cone set $Z_<$ for symmetric rules}; if $q_1$ and $q_2$ are symmetric and $\Phi_<(q_1) = \Phi_<(q_2)$, then $\Phi(q_1) = \Phi(q_2)$ too. Fix a randomized $q$ that satisfies weak feasibility: $q_k(z) = 0$ for $k>K_B(z)$ and $F_j(q)\leq \alpha$ for all $j=1,\ldots,n$, and let $\bar{q}$ be its symmetrization. Define $\mathcal{Q}$ as the set of $q' = (q_0',\ldots,q_n')\in L_\infty(Z_<)^{n+1}$ satisfying the following conditions:
    \begin{itemize}
        \item (C1) $q_k'(z) \geq 0$ for every $k$ and $\sum_k q_k'(z) = 1$ almost everywhere on $Z_<$. 
        \item (C2) $q_k'(z) = 0$ whenever $\bar{q}_k(z) = 0$ for every $k$.
        \item (C3) $\Phi_<(q'(z)) = \Phi_<(\bar{q}(z))$.
    \end{itemize}
    $\mathcal{Q}$ is nonempty since $\bar{q}$ restricted to $Z_<$ is in $\mathcal{Q}$, and it is convex since both (C1) and (C2) are preserved under convex combinations. Let's define $t\in[0,1]$ and $p(z) = tq'(z) + (1-t)q''(z)$ for $q', q''\in\mathcal{Q}$. Then whenever $\bar{q}_k(z)=0$, both $q_k'(z)$ and $q_k''(z)$ are also zero, meaning that $p_k = 0$ too. $\Phi$ is also a linear function; $\Phi(p) =t\Phi(q') + (1-t)\Phi(q'')=\Phi(\bar{q})$. 
    
    More importantly, $\mathcal{Q}$ is a subset of a weak* compact set. We can see this by noting that for every $q'\in\mathcal{Q}$, $0\leq q_k'\leq 1$, meaning that $\lVert q_k'\rVert_\infty\leq 1$. The Banach-Alaoglu theorem tells us that the unit ball of $L^\infty$ is weak* compact with the associated dual functions $h\in L_1$, and a finite $n+1$-degree product of compact sets is also compact. Furthermore, we have that $\mathcal{Q}$ is closed in weak* topology because of the following equivalences (for which $h$ is an arbitrary $L_1$ function):
    \begin{enumerate}
        \item $q_k' \geq 0$ for every $k$ and almost everywhere on $Z_< \iff \int_{Z_<} q_k'(z) h(z) dz \geq 0$ for all $h\in L_1, h\geq 0$.
        \item $\sum_k q_k'(z) =1\iff \int _{Z_<}\sum_k q_k'(z)h(z)dz = \int_{Z_<}h(z)dz$ for all $h\in L_1$.
        \item $q_k'(z) = 0$ whenever $\bar{q}_k(z)=0$ for every $k$ $\iff \int _{Z_<} q_k'(z) \mathbbm{1}_{\bar{q}_k(z) = 0}h(z)dz = 0$ for all $h\in L_1$, for each $k$.
        \item $\Phi_<(q'(z)) = \Phi_<(\bar{q}(z))$ is closed by the simple fact that the function $q\rightarrow \sum_{k}\int _{Z_<} q_k(z) \varphi_k(z)dz$ is continuous in the weak* topology, since each coordinate of $\varphi_k(z)$ is $L_1$. As such, its level set is closed. That is, we can write $\{q: \Phi_<(q'(z)) = \Phi_<(\bar{q}(z))\} = \bigcap_{c=1}^{n+1}\Phi_{<,c}^{-1}\{\Phi_{<,c}(\bar{q}(z))\}$ with $\Phi_{<,c}$ denoting the $c$-th component of $\Phi_<$. Each of the items in the intersection is the preimage of a closed set (a point, actually) under a weak*-continuous mapping; the intersection is therefore also closed. 
    \end{enumerate}
    Hence $\mathcal{Q}$ is a weak*-closed subset of a weak*-compact set, and is thus compact. It follows from the Krein-Milman theorem that $\mathcal{Q}$ has an extreme point, $q^*$, such that $q^*$ cannot be written as $\frac{1}{2}(q^+  + q^-)$, where $q^+$ and $q^-$ are distinct elements of $\mathcal{Q}$.

    Now suppose $q^*$ was not deterministic almost everywhere on $Z_<$. Then let $N:= \{z\in Z_<: \max_k q_k^*(z) <1\}$ be the set of points on which $q^*$ places mass on more than one point. Since $q^*$ is assumed to not be deterministic, $N$ must have positive measure. Take a $z\in N$. At least $2$ distinct actions, $k_1<k_2$, are assigned positive probability for this $z$. Let's say that both actions are assigned probability at least $1/m$ for some $m\geq 1$. So we have that $z\in E_{k_1,k_2,m}:=\{z\in Z_<: q_{k_1}^*(z) \geq 1/m, q_{k_2}^*(z) \geq 1/m\}$. This implies that:
    \begin{equation}
        \begin{split}
            N\subseteq \bigcup _{k_1<k_2}\bigcup_{m=1}^\infty E_{k_1,k_2,m}
        \end{split}
    \end{equation}
    Since $N$ has positive measure, at least one of these sets $E_{k_1,k_2,m}$ must also have positive measure. Choose one and denote it as $E\subseteq Z_<$. Split $E$ into $n+2$ disjoint pieces $E_1,\ldots,E_{n+2}$ such that their union forms $E$. Since Lebesgue measure has no atoms, we may choose these disjoint splits such that $E_i$ each have positive Lebesgue measure. Define the function:
    \begin{equation}
        \begin{split}
            h(z) = \sum_{i=1}^{n+2} c_i \mathbbm{1}\{z\in E_i\}
        \end{split}
    \end{equation}
    for constants $c_1,\ldots, c_{n+2}$, and note that $\int_{Z_<} h(z) (\varphi_{k_1}(z) - \varphi_{k_2}(z))dz\in\mathbb{R}^{n+1}=0$ can be enforced by choosing $c_1,\ldots,c_{n+2}$ appropriately; define $v_i$ as $\int_{E_i} (\varphi_{k_1} - \varphi_{k_2})dz$ so that $\int_{Z_<} h(z) (\varphi_{k_1}- \varphi_{k_2})dz = \sum_{i=1}^{n+2}c_i v_i$. The problem then reduces to finding $c\neq 0$ with $\sum_i c_i v_i = 0$. Notice that each of the vectors $v_i\in \mathbb{R}^{n+1}$, while the vector $c=(c_1,\ldots,c_{n+2})\in\mathbb{R}^{n+2}$. So we have $n+2$ vectors, each of which lie in $\mathbb{R}^{n+1}$, which must therefore be linearly dependent. So there exists a vector $c$, not identically zero, such that $\sum_{i=1}^{n+2}c_i v_i = 0$. Define $\epsilon=1/m$ and rescale $c$ such that $\max_i |c_i| \leq \epsilon$; as a result, $|h(z)|\leq \epsilon$. 

    As a result, we have a function $h(z)$ such that $h(z) = 0$ when $z\notin E$, $h(z)\neq0$ on a set of positive measure in $Z_<$, and $\int_{Z_<} h(z) (\varphi_{k_1} - \varphi_{k_2})dz = 0 \in \mathbb{R}^{n+1}$. 

    Now define a new randomized rule, $q^+(z)$, which assigns $q_{k_1}^*(z) + h(z)$ mass on $k_1$ and $q_{k_2}^*(z) - h(z)$ mass on $k_2$, and is otherwise equivalent to $q^*(z)$. Define $q^-(z)$ to place $q_{k_1}^*(z) - h(z)$ mass on $k_1$ and $q_{k_2}^*(z)+h(z)$ mass on $k_2$, and is otherwise equivalent to $q^*(z)$. The construction of $q^+$ and $q^-$ is not contradictory or pathological: on the set $E$, $q^*(z)$ returns $k_1$ and $k_2$ with probability $\geq \epsilon$, and $|h(z)| \leq \epsilon$. As a result, subtracting by $h$ won't make the probability negative. Furthermore, we know that $q_{k_1}^*(z) \geq \epsilon$ and $q_{k_2}^*(z)\geq \epsilon$ for $z\in E$; thus, $q_{k_1}^*(z) + h(z) \leq q_{k_1}^*(z) + q_{k_2}^*(z)\leq 1$. We now need to verify (C1), (C2), and (C3). Notice that only the probabilities associated with actions $k_1,k_2$ change under $q^+, q^-$, and only on $E$, where $q_{k_1}^*, q_{k_2}^*>0$. Since we add mass to $k_1$ and remove mass from $k_2$ (or vice versa), and we know from the above calculations that this is not contradictory, the probabilities must still add up to one---hence (C1) holds.  Since $q^*\in\mathcal{Q}$, it must also be the case that $\bar{q}_{k_1}, \bar{q}_{k_2}>0$ there as well, meaning that when $\bar{q}_k = 0$, $q_k^+, q_k^-$ are also zero---this is (C2). Lastly, we note that $\Phi_<(q^+) = \Phi_<(q^*) + \int_{Z_<} h(z) (\varphi_{k_1}(z) - \varphi_{k_2}(z))dz  = \Phi_<(q^*)$, by our choice of $h$ and $c$. This is (C3). The same holds for $q^-$, and we have that $q^+, q^-\in\mathcal{Q}$. 

    But also note that $q^* = \frac{1}{2}(q^+ + q^-)$. So $q^*$ is no longer an extremal point. This is a contradiction, so we must have that $q^*$ is deterministic almost everywhere on $Z_<$; that is, there is a measurable $K_< :Z_<\rightarrow\{0,\ldots,n\}$ with $q_{K_<(z)}^*(z) = 1$ for almost every $z\in Z_<$. Define $\Delta$ to be the set: $\Delta:= \{z: z_i=z_l, i\neq l\}$. This is a Lebesgue-null set. Then let $\text{sort}(z):=\{z_{[1]}, z_{[2]},\ldots, z_{[n]}\}$, where $z_{[i]}$ is the $i$th order statistic of the vector $z$. Now we may write $K(z)$ to be the count associated with $q^*(z)$:
    \begin{equation}
        \begin{split}
            K(z) = \begin{cases}
            K_<(\text{sort}(z)) & z\notin \Delta \\
            0 & z\in \Delta
            \end{cases}
        \end{split}
    \end{equation}
    This is well defined; $\text{sort}(z)\notin Z_<$ when $z \in \Delta$, so we deliberately set $K(z)=0$ here. This $K(z)$ is symmetric by construction and agrees with $K_<(z)$ on $Z_<$. We may now verify the following points:
    \begin{enumerate}
        \item We know that $K$ and $\bar{q}$ are both symmetric, so we may write $\Phi(K(z)) = n!\Phi_<(K_<) = n!\Phi_<(q^*) = n!\Phi_<(\bar{q}) = \Phi(\bar{q}) = \Phi(q)$. The first equality is by the fact that for symmetric $q$, $\Phi(q) = n!\Phi_<(q)$. The second equality is definitional, the third is by condition (C3), and the fourth is for the same reason as the first equality. The fifth is due to Lemma \ref{lem:symlemma}, which tells us that $\Phi$ is invariant to symmetrization.
        \item For almost every $z\in Z_<$, $q_{K_<(z)}^*(z) = 1>0$. The contrapositive of condition (C2) then forces $\bar{q}_{K_<(z)}(z)>0$, so $K_<(z) \leq K_B(z)$. Since $K_B(z)$ is symmetric, we then have, for $z\notin \Delta$, $K(z) = K_<(\text{sort}(z)) \leq K_B(\text{sort}(z)) = K_B(z)$. For $z\in\Delta$, we have $K(z) = 0 \leq K_B(z)$. To make this hold for all $z$, define $K(z)=0$ on all exceptional sets. 
        \item Since $\Phi(K(z)) = \Phi(q)$, $K(z)\leq K_B(z)$, and $K(z)$ is symmetric, it follows that $K$ is feasible in addition to being deterministic.
     \end{enumerate}
Let us define:
     \begin{equation}
         \begin{split}
             V^*_{\text{det}} = \sup\bigg\{\int m_\pi(z) u_{K(z)}(z)dz, K(z)\text{ is feasible (deterministic)}\bigg\}
         \end{split}
     \end{equation}
     Then $V_{\text{det}}^*\leq V^*$, since all symmetric deterministic rules are randomized, so the supremum is being taken over a smaller set. At the same time, however, we now know that $V_{\text{det}}^* \geq V^*$, since for any weakly feasible $q$ there is a deterministic symmetric rule $K$ with $\text{obj}(K) = \text{obj}(q)$. It follows that $V_{\text{det}}^* \geq \text{obj}(q)$. Take a supremum over the right hand side to get the desired inequality. We therefore have strong duality, $V_{\text{det}}^* = V^* = D(\lambda^*) = \min_{\lambda\geq 0}D(\lambda)$. 

     \end{proof}

     \begin{lemma}\label{lem:existence}
         There exists a feasible rejection rule $K(z)$ such that $\int m_\pi(z) u_{K(z)}(z)dz = V^*_{\text{det}}$. 
     \end{lemma}

\begin{proof}
     It remains to be seen that an optimal solution exists. We proceed with this final verification. Consider the randomized rules that satisfy the following conditions: (1) $q_k(z)\geq 0$, (2) $\sum_k q_k(z) =1$, (3) $q_k(z) = 0$ for $k> K_B(z)$, and (4) $q_k(\sigma z) = q_k(z)$ for every permutation $\sigma$. Define by $\mathfrak{Q}$ the set of all such rules. Notably, if $q\in \mathfrak{Q}$, it follows that $\lVert q_k\rVert_\infty\leq 1$, so $\mathfrak{Q}$ lies in a finite product of unit balls of $L_\infty$. This is a weak* compact set. It then suffices to show that $\mathfrak{Q}$ is weak*-closed to show that it is compact. To see this, we note the following characterizations:
     \begin{enumerate}
         \item $q_k(z)\geq 0 \iff \int q_k(z) f(z) dz \geq 0$ for all $f\geq 0$, $f\in L_1$. 
         \item $\sum_k q_k(z) = 1 \iff \int (\sum_k q_k(z) - 1)f(z)dz = 0$ for all $f\in L_1$.
         \item $q_k(z) = 0 $ for $k>K_B(z) \iff \int q_k(z)\mathbbm{1}\{k>K_B(z)\}f(z)dz = 0$ for all $f\in L_1$. 
         \item $q_k(\sigma z) = q_k(z) \iff \int q_k(f - f\circ \sigma^{-1}) dz=0$ for all $f\in L_1$.
     \end{enumerate}
     It then follows that $\mathfrak{Q}$ is weak*-closed, since each of the above conditions are written as a $L_\infty$ function integrated against an $L_1$ function, which is continuous in weak* topology. Thus, $\mathfrak{Q}$ is a closed subset of a compact set; it is therefore weak*-compact. We recall the definition of $\varphi_k(z):= ( g_1(z)d_{1,k}(z),\ldots,g_n(z)d_{n,k}(z), m_\pi (z)u_k(z))$. Furthermore, $\Phi(q) = \int \sum_k q_k(z)\varphi_k(z)dz$. Notice that each component of $\varphi_k$ is $L_1$, and that $\Phi(q) = \sum_k \int q_k(z) \varphi_k(z)dz$. It follows that the mapping $q_k\rightarrow\int q_k(z)\varphi_k(z)dz$ is weak*-continuous. From this we have that the mapping $q\rightarrow\Phi(q)$ is also weak* continuous. Now define $\mathfrak{Q}_F$ to be the set of feasible randomized rules:
     \begin{equation}
         \begin{split}
             \mathfrak{Q}_F:= \mathfrak{Q}\cap \bigcap_{j=1}^n \bigg\{q:F_j(q)\leq \alpha\bigg\}
         \end{split}
     \end{equation}
     We note that $F_j(\cdot)$ is weak* continuous by weak*-continuity of the function $\Phi$. We furthermore know that $(-\infty, \alpha]$ is a closed set in $\mathbb{R}$, and so the set $C_j := \{q:F_j(q)\leq \alpha\} = F_j^{-1}((-\infty, \alpha])$ is the preimage of a closed set under a continuous mapping, which consequently is also closed. It follows from this that $\mathfrak{Q}_F$ is closed, and therefore weak*-compact.  

     Finally, notice that $\text{obj}(q) = \sum_{k=1}^n \int q_k(z) m_\pi(z) u_k(z)dz$. The function $m_\pi(z) u_k(z)\in L_1$, and the function $q_k\in L_\infty$. It follows that $\text{obj}(q)$ is weak*-continuous. On the compact set $\mathfrak{Q}_F$ it must therefore achieve a maximal point, $q^\text{opt}$, such that $\text{obj}(q^{\text{opt}}) = V_{\text{sym}}^* = V^*$. To extend this to deterministic rules, simply use Lemma \ref{lem:deterministic} to find a deterministic rule $K$ such that $\Phi(K) = \Phi(q^{\text{opt}})$ and $0\leq K(z)\leq K_B(z)$. It follows that $V^*_{\text{det}}\leq V^*_{\text{sym}}=\text{obj}(K)\leq V^*_{\text{det}}$, and so $\text{obj}(K) = V^*_{\text{det}}$. 
\end{proof}

The proof of the main theorem then follows. In particular, Lemma \ref{lem:weakfeasibility} tells us that a minimizer $\lambda^*$ of $D(\lambda)$ exists. Lemma \ref{lem:conditionalstatement} also tells us that showing that $V^*_{\text{det}}=V^*$ suffices for proving the strong duality result. Lemma \ref{lem:symlemma} is then used to prove Lemma \ref{lem:deterministic}, which gives us $V^* = V^*_{\text{det}}$. Hence, strong duality holds. Lemma \ref{lem:existence} then tells us that an optimal solution exists. 
     
\end{proof}

\begin{lemma}[Restricting to Prefix Rules]
   Under the assumptions of Section~3, let $R(z)$ be any deterministic rejection rule that is jointly valid (controls frequentist FDR and posterior FDR with respect to $\pi$), and let $K(z)=|R(z)|$. There exists a deterministic, permutation-invariant rejection count $K^\dagger(z)$ such that rejecting the $K^\dagger(z)$ smallest local false discovery rates yields a feasible rule with at least as large a prior-averaged expected true discovery count as $R(z)$. If $K(z)$ is permutation-invariant, one may take $K^\dagger(z)=K(z)$.
\end{lemma}

\begin{proof}
    Let $R(z)$ be any rule whose size $K(z) = |R(z)|$ is permutation-invariant. The rejection set $R(z)$ itself is arbitrary subject to that restraint. Let $R^\downarrow(z)$ be the associated prefix rule that rejects the same number of hypotheses but only rejects those with the smallest local false discovery rates. Fix any $\theta$ with $j$ nulls. Then we can write:
\begin{equation}\label{eq:prefix}
    \begin{split}
        \text{FDR}_\theta(R^\downarrow(z)) &= {n\choose j}^{-1}\sum_{\theta':M(\theta')=j} \text{FDR}_{\theta'}(R^\downarrow(z))\\
            &= {n\choose j}^{-1}\sum_{\theta':M(\theta')=j} \int \frac{1}{K(z)\vee 1} \sum_{i\in R^{\downarrow}(z)} (1-\theta_i')p(z|\theta')dz\\
            &= \int \frac{1}{K(z)\vee 1}\sum_{i\in R^\downarrow(z)} g_j(z) \ell_{j,i}(z)dz\\
            &\leq \int \frac{1}{K(z)\vee 1}\sum_{i\in R(z)}g_j(z) \ell_{j,i}(z)dz\\
            &= {n\choose j}^{-1}\sum_{\theta':M(\theta')=j}\text{FDR}_{\theta'}(R(z))\\
            &\leq \max_{\theta':M(\theta')=j}\text{FDR}_{\theta'}(R(z))
    \end{split}
\end{equation}
The first inequality is due to the observation made in Lemma \ref{lem:ratiorankingsupp}; since $R^\downarrow(z)$ rejects the indices with the smallest likelihood ratios $r_i$, and those likelihood ratios order $\ell_{j,i}(z)$, it follows that the sum over $R^\downarrow(z)$ is smaller than the sum over $R(z)$. 

It then suffices to recognize that $R^\downarrow(z)$ induces a larger posterior expected true discovery count and a lower posterior FDR. Hence, among permutation-invariant rejection counts $K(z)$, it suffices to consider only those rules that reject the $K(z)$-smallest local false discovery rates; if $R(z)$ is feasible but does not reject the smallest local false discovery rates, then $R^\downarrow(z)$ achieves higher power, lower posterior FDR, and maintains an error rate beneath $\alpha$. For the purposes of the paper, this result alone suffices.

A more ambitious goal than this would be to show that the symmetric prefix rule is optimal over all deterministic rejection rules, not just those with permutation-invariant counts. We pursue this via a short extension of the above argument. Consider an arbitrary deterministic jointly valid rule $R(z)$, and \textit{do not assume} that $K(z) = |R(z)|$ is permutation-invariant. Define the function (this is \textbf{not} the frequentist false discovery rate curve under the given assumptions, or lack thereof):
\begin{equation}
    \begin{split}
        F_j(K(z)) :=\int g_j(z) d_{j,K(z)}(z)dz =  {n\choose j}^{-1} \sum_{\theta':M(\theta')=j} \text{FDR}_{\theta'}(R^\downarrow(z))
    \end{split}
\end{equation}
It follows that $F_j(K(z))\leq \alpha$, by precisely the same calculations as in (\ref{eq:prefix}). The randomized rejection rule $\{q_k(z)\}_{k=0}^n$ characterized by $q_{K(z)}(z)=1$ is then weakly feasible. By Lemma \ref{lem:deterministic}, there exists a deterministic, permutation-invariant count function $K^\dagger(z)\leq K_B(z)$ with the same power and the same integrated risk $F_j(K^\dagger(z))$ as $K(z)$. By Theorem \ref{thm:errorratessupp}, for every configuration $\theta$ with $M(\theta)=j$, the prefix rule based on $K^\dagger(z)$ has the frequentist error rate curve $\text{FDR}_\theta(R_{K^\dagger(z)}(z)) = F_j(K^\dagger(z)) = F_j(K(z))\leq \alpha$ as a result of its symmetry. The final symmetric prefix rule has at least as much prior-averaged power as the original rule and satisfies the pointwise posterior FDR bound by (C2) in Lemma \ref{lem:deterministic}. As such, there is a deterministic symmetric rejection count $K^\dagger(z)$ for which rejecting the smallest local false discovery rates exhibits at least as much power as $R(z)$ while remaining jointly valid. 
\end{proof}

\begin{lemma}[Unique Maximizer]\label{lem:uniquemaxsupp}
    Suppose $f_0$ and $f_1$ are real-analytic and $f_1(z)\neq f_0(z)$ on a set of positive Lebesgue measure. Define $\lambda_j^\circ := n(n-j)w_j /j$. Then the maximizer of $s_{\lambda}(z,k);0\leq k\leq K_B(z)$ is unique for almost every $z$ when $\lambda\neq \lambda^\circ$, and when $\lambda=\lambda^\circ$, uniqueness holds almost everywhere on the set $\{K_B(z)<n\}$. 
\end{lemma}

\begin{proof}
    It suffices to show that, for each pair $k,k'$ with $k<k'$, the event $T_{k,k'} = \{z: s_\lambda(z,k)=s_{\lambda}(z,k')\}$ has lebesgue measure zero. Towards this end, a useful fact is that if a function $h$ is real-analytic and not identically zero, then $\{h=0\}$ has measure zero. Consequently, to show that $\{h=0\}$ is null, it is enough to find one point where $h\neq 0$. For this we must first remove the sorting: for each ordering $\sigma$ of $\{1,\ldots, n\}$, define the same formula with the ordering held fixed:
    \begin{equation}
        \begin{split}
            s^\sigma(z,k) = m_\pi(z) \sum_{s=1}^k (1-L^\pi_{\sigma(s)} (z)) - \sum_j \lambda_j g_j(x) \frac{1}{k}\sum_{s=1}^k \ell_{j, \sigma(s)}(z)
        \end{split}
    \end{equation}
    Notably, if $L_i^\pi(z)$ are all distinct and sort in the order $\sigma$, then $s^\sigma(z,k) = s_\lambda(z,k)$. Therefore, we may write:
    \begin{equation}
        \begin{split}
            T_{k,k'} \subseteq \{z: L_i^\pi(z) = L_{i'}^\pi(z) \text{ for some }i\neq i'\} \cup \bigcup_\sigma\{z: s^\sigma(z,k')- s^\sigma(z,k)=0\}
        \end{split}
    \end{equation}
    It is simple to show that, since $f_0$ and $f_1$ are both real-analytic, that $g_j$, $m_\pi$, $L_i^\pi$, and $\ell_{j,i}$ are all real-analytic. Hence, $L_i^\pi - L_{i'}^\pi$ and $s^\sigma(\cdot,k) - s^\sigma(z,k')$ are all real-analytic as well. It therefore suffices to show that these two terms are not identically equal to zero.

    We begin with the latter. Defining $j = M(\theta)$, $S_k = \{\sigma(1),\ldots,\sigma(k)\}$ with $S_0 = \emptyset$ and $N_k(\theta)$ to be the number of nulls inside $S_k$, a tedious but simple calculation shows that we can write $s^\sigma(z,k)$ in the following manner:
    \begin{equation}
        \begin{split}
            s^\sigma(z,k) &= \underbrace{m_\pi(z)\sum_{i\in S_k} (1-L_i^\pi(z))}_{(I)} - \underbrace{\sum_{j=1}^n \lambda_j g_j(z) \frac{1}{k}\sum_{i\in S_k} \ell_{j,i}(z)}_{(II)}\\
        \end{split}
    \end{equation}
    Notice that we can write $m_\pi(z)(1-L_i^\pi(z)) = \sum_\theta \pi(\theta) p(z|\theta)\theta_i$, since the term on the left is simply the probability of $\text{Pr}_\pi(z, \theta_i=1)$. Summing this over $i\in S_k$ and we have that (I) is equal to $\sum_\theta\pi(\theta)(k-N_k(\theta))p(z|\theta)$, which can be expressed as:
    \begin{equation}
        \begin{split}
            (I) = \sum_\theta{n\choose M(\theta)}^{-1} w_{M(\theta)}(k-N_k(\theta)) p(z|\theta)
        \end{split}
    \end{equation}
    since $\pi(\theta) = w_{M(\theta)}{n\choose M(\theta)}^{-1}$, and $\sum_{i\in S_k}\theta_i = k-N_k(\theta)$. For term (II), we can calculate:
    \begin{equation}
        \begin{split}
            \ell_{j,i}(z) &= \frac{\sum_{\theta:M(\theta)=j} \pi(\theta)p(z|\theta)(1-\theta_i)}{\sum_{\theta:M(\theta)=j} \pi(\theta)p(z|\theta)}\\
            &= \frac{\sum_{\theta:M(\theta)=j} p(z|\theta)(1-\theta_i)}{\sum_{\theta:M(\theta)=j}p(z|\theta)}
            \\
            g_j(z)\ell_{j,i}(z)&= {n\choose j}^{-1} \sum_{\theta:M(\theta)=j} p(z|\theta)(1-\theta_i)\\
            g_j(z)\sum_{i\in S_k}\ell_{j,i}(z)&={n\choose j}^{-1}\sum_{\theta:M(\theta)=j}p(z|\theta)N_k(\theta)\\
            (II)&= \sum_\theta {n\choose M(\theta)}^{-1}\lambda_{M(\theta)} \frac{N_k(\theta)}{k}p(z|\theta)
        \end{split}
    \end{equation}
    This gives us, finally:
    \begin{equation}\label{eq:linearform}
        \begin{split}
            s^\sigma(z,k) &= \sum_\theta{n\choose M(\theta)}^{-1}\bigg(w_{M(\theta)}(k-N_k(\theta)) - \lambda_{M(\theta)} \frac{N_k(\theta)}{k}\bigg)p(z|\theta)\\
            &= \sum_\theta c_k(\theta) p(z|\theta)
        \end{split}
    \end{equation}
That is, $s^\sigma(z,k)$ can be expressed as a linear combination of the likelihood $p(z|\theta)$, with the coefficients $c_k(\theta)$ being agnostic to the data $z$. 
    
    This decomposition is useful for later. For pairs $k\geq 1$, evaluate the function $s^\sigma(\cdot,k') - s^\sigma(\cdot, k)$ at the diagonal point $x = (a,\ldots,a)$. With this, the product likelihood decomposes $p(x|\theta) = f_0(a)^{M(\theta)}f_1(a)^{n-M(\theta)}$. For now write $h_j = f_0(a)^j f_1(a)^{n-j}$. Then $p(x|\theta) = h_j$ for every $\theta$ with $M(\theta)=j$. Furthermore, $h_j>0$ since $f_0,f_1>0$. It follows that $g_j(x) = h_j$, since each of the ${n\choose j}$ likelihoods implied by $j$ nulls are all equal on the diagonal. Of course, if we enforce $\theta_i=0$ with $j$ nulls, then there are ${n-1\choose j-1}$ possible configurations of hypotheses; fix position $i$ as null and choose the other $j-1$ nulls from the remaining $n-1$ positions. So we have:
    \begin{equation}
        \begin{split}
            g_j(x) \ell_{j,i}(x) &= {n\choose j}^{-1} \sum_{\theta:M(\theta)=j, \theta_i=0} p(x|\theta)\\
            &={n\choose j}^{-1}{n-1\choose j-1} h_j\\
            &= \frac{j}{n}h_j
        \end{split}
    \end{equation}
    Dividing by $g_j = h_j$ gives $\ell_{j,i}(x) = j/n$ for every $i$. We can then calculate $d_{j,k}^\sigma = \frac{1}{k}\sum_{s=1}^k \ell_{j,\sigma(s)} = j/n$. We also have that $m_\pi(x) = \sum_j w_jh_j$ and so: 
    \begin{equation}
        \begin{split}
            \sum_{\theta:\theta_i=0} \pi(\theta)p(x|\theta) = \sum_{j=1}^n \frac{w_j}{{n\choose j}} h_j {n-1\choose j-1} = \sum_{j=1}^n w_j h_j \frac{j}{n}
        \end{split}
    \end{equation}
The second equality is simply grouping $\theta$ by the number of nulls inside it. Since $\theta_i=0$ is fixed, this amounts to ${n-1\choose j-1}$ configurations for each $j$. We also note that $\text{Pr}_\pi(M(\theta)=j|x) = w_jh_j/m_\pi(x)$. Therefore:
\begin{equation}
    \begin{split}
        L_i^\pi(x) = \frac{1}{n}\sum_{j=1}^n j \frac{w_j h_j}{m_\pi(x)} = \frac{\mathbb{E}_\pi[M(\theta)|x]}{n}
    \end{split}
\end{equation}
Substituting this into the definition of $s^\sigma(x,k)$, we have:
\begin{equation}
    \begin{split}
        s^\sigma(x,k) &= m_\pi(x) \sum_{s=1}^k \bigg(1 - \frac{\mathbb{E}_\pi[M|x]}{n}\bigg) - \sum_{j=1}^n \lambda_j h_j \frac{j}{n}\\
        &= k m_\pi(x) \bigg(1- \frac{\mathbb{E}_\pi[M|x]}{n}\bigg) - \frac{1}{n}\sum_{j=1}^n j\lambda_j h_j
    \end{split}
\end{equation}
Subtracting, we have:
\begin{equation}
    \begin{split}
        s^\sigma(x,k') - s^\sigma(x,k) = (k'-k) m_\pi(x) \bigg(1 - \frac{\mathbb{E}_\pi[M|x]}{n}\bigg)
    \end{split}
\end{equation}
    
    This is a strictly positive quantity: $m_\pi>0$ since $f_0$ and $f_1$ are strictly positive, $k'-k\geq 1$, and $\mathbb{E}_\pi[M|x]< n$, since $w_j>0$ for some $j\leq n-1$. Now consider pairs with $k=0$. Here we know that $s^\sigma(\cdot,0)=0$, so we need $s^\sigma(\cdot,k')\neq 0$ identically. Use Equation (\ref{eq:linearform}). Since $f_0$ and $f_1$ are probability density functions that differ on a set of positive lebesgue measure, they must be linearly independent. The associated $n$-product functions $p(z|\theta)$ are also linearly independent. We therefore have:
    \begin{equation}
        \begin{split}
            s^\sigma(\cdot,k') = 0 \iff c_{k'}(\theta) =0 \text{ for every }\theta\in\Theta
        \end{split}
    \end{equation}
    Define $N = N_{k'}(\theta)$. We note that $c_{k'}(\theta)=0$ if and only if the function $h_j(N)=w_j (k' - N) - \lambda_j \frac{N}{k'} = w_jk' - N(w_j + \lambda_j/k')=0$. Pick the $j$ with $w_j>0$. Then for that $j$, the slope function of $h_j(N)$ is strictly decreasing. A strictly decreasing function can only be equal to $0$ at one point. So it suffices to show that $N$ can take at least two values. For this it suffices to recognize that, as $\theta$ ranges over configurations with $j$ nulls, $N$ must necessarily take every integer value in
    $N\ \in [\max(0, j-(n-k')), \min(j,k')]$. This follows from simply observing that $N\leq \min(j,k')$, while $j-N\leq n-k'$.

    Suppose $k'<n$ and $j\leq n-k'$. That is, all nulls can fit outside of $S_{k'}$. This implies that the lower end is $0$ and the upper end is $\min(j,k')\geq 1$, so the range of $N$ is at least $\{0,1\}$. Now suppose $j>n-k'$. The range of $N$ is then $\min(j,k') - (j-n+k')$. If $j\leq k'$, then the difference is $n-k'\geq 1$ and if $j>k'$, then the difference is $n-j\geq 1$. This is due to the fact that we assume that $w_j>0$ for $1\leq j\leq n-1$, and we additionally restrict ourselves here to when $k'<n$. For when $k'=n$, we recognize that $N=j$. Then the condition $c_{k'}(\theta)=0$ for all $\theta$ is equivalent to:
    \begin{equation}
        \begin{split}
            w_j(n-j)-\lambda_j \cdot\frac{j}{n}=0 \iff \lambda_j = \frac{n(n-j) w_j}{j}=\lambda_j^\circ\text{ for all }j
        \end{split}
    \end{equation}
So if $\lambda_j = \lambda_j^\circ$ for all $j$, then the maximizer may not be unique. However, if $\lambda_j$ is any other value, then uniqueness holds. This is specifically for the case where $k'=n$---for $k'<n$, a unique solution holds throughout. 

    To deal with $L_i^\pi(z) - L_{i'}^\pi(z)$, let us define $r(z) = f_0(z)/f_1(z)$. Since $f_0\neq f_1$, there exists $a$ and $b$ such that $r(a)\neq r(b)$. Choose any $x$ with $x_i = a$ and $x_{i'} = b$. Let $A := \{\theta: \theta_i = 0, \theta_{i'}=1\}$ and $B = \{\theta: \theta_i = 1, \theta_{i'}=0\}$. Let us say that $\theta\in A$ and $\theta'\in B$. $\theta$ and $\theta'$ have the same prior mass by exchangeability. Then we know that the likelihood ratio can be written as:
    \begin{equation}
        \begin{split}
            \frac{p(x|\theta)}{p(x|\theta')} = \frac{f_0(a) f_1(b)}{f_1(a) f_0(b)} = \frac{f_0(a)/f_1(a)}{f_0(b)/f_1(b)}= \frac{r(a)}{r(b)}
        \end{split}
    \end{equation}
We may also write the posterior probability of $A$ as:
\begin{equation}
    \begin{split}
        \text{Pr}(A | z) &= \frac{\sum_{\theta\in A} \text{Pr} (\theta) p(z|\theta)} {m_\pi(z)}\\ &= \frac{\sum_{\theta'\in B} \text{Pr}(\theta')p(z|\theta') \cdot r(a)/r(b)}{m_\pi(z)}\\
        &= \frac{r(a)}{r(b)} \sum_{\theta'\in B} \frac{\text{Pr}(\theta') p(z|\theta')}{m_\pi(z)}\\
        &= \frac{r(a)}{r(b)} \text{Pr}(B|z)
    \end{split}
\end{equation}
Since $p(z|\theta)>0$, $\text{Pr}(B|z)$ is positive when some $\theta\in B$ has positive prior probability. Now notice that $\pi_j >0$ for some $1\leq j\leq n-1$. Build a configuration with $j$ nulls in $B$: let $\theta_i = 1$, $\theta_{i'} = 0$. Then choose $j-1$ other nulls among the $n-2$ other indices. This configuration has $j$ nulls, and so its prior probability is $\pi_j/{n\choose j}>0$. So $\text{Pr}(B|z)>0$ and by a symmetric argument $\text{Pr}(A|z)>0$. Now notice that:
\begin{equation}
    \begin{split}
        L_i^\pi(z) &= \text{Pr}(\theta_i=0|z) = \text{Pr}(\theta_i = 0, \theta_{i'}=1|z) + \text{Pr}(\theta_i = 0, \theta_{i'} = 0|z)\\
        L_{i'}^\pi(z) &=  \text{Pr}(\theta_{i'}=0|z) = \text{Pr}(\theta_{i'} = 0, \theta_{i}=1|z) + \text{Pr}(\theta_{i'} = 0, \theta_{i} = 0|z)\\
        L_i^\pi(z) - L_{i'}^\pi(z)&= \text{Pr}(A|z) - \text{Pr}(B|z)\\
        &= \Big(\frac{r(a)}{r(b)}-1\Big) \text{Pr}(B|z)
    \end{split}
\end{equation}
But we know that $r(a)\neq r(b)$, so $r(a)/r(b)-1\neq 0$. We know that $\text{Pr}(B|z)>0$, so $L_i^\pi(z) - L_{i'}^\pi(z) \neq0$. 
\end{proof}

\begin{theorem}[Sun \& Cai Family]\label{thm:SCfamilysupp}
Letting $h_{j,t}(z):=\sum_{k=1}^n Q_j(k|z)\mathbbm{1}\{q_k(z)\leq t\}$, we have that $Q_j(q_k(z)\leq t) = \mathbb{E}_{z\sim g_j(\cdot)}[h_{j,t}(z)]$. Consequently, by the equivalence between $\text{FDR}_j$-thresholding and $Q_j$-thresholding, we may write:
\begin{equation}
\begin{split}
t^* = \sup\{t\in[0,\alpha]: \max_{1\leq j\leq n}j/n\cdot \mathbb{E}_{z\sim g_j(\cdot)}[h_{j,t}(z)] \leq \alpha\} 
\end{split}
\end{equation}
\end{theorem}
\begin{proof}
It is simple enough to see that $B_j(\mathcal{Z}\times \{1,\ldots,n\}) = \sum_{k=1}^n \int b_{j,k}(z)dz = \int g_j(z) d_{j,n}(z)dz= j/n$, since $d_{j,n}(z)=j/n$. It follows that $Q_j = B_j\cdot n/j$ is a probability measure, and by the equivalence between the frequentist error rate curve and $B_j$, we then consequently have $\text{FDR}_j(R_{K_t(z)}(z))\leq \alpha$ if and only if $Q_j(q_k(z)\leq t)\leq n\alpha/j$. The expression for $Q_j(\cdot|z)$ can be solved for by marginalizing out $k$:
\begin{equation}
    \begin{split}
        Q_j(z) &= \sum_{k=1}^n Q_j(k,z)\\ &= \frac{n}{j}\cdot\sum_{k=1}^n g_j(z) (d_{j,k}(z) - d_{j,k-1}(z))\\
        &=\frac{n}{j}\cdot \frac{j}{n}g_j(z) = g_j(z)
    \end{split}
\end{equation}
So we the conditional distribution of $Q_j(k|x)$ is:
\begin{equation}
    \begin{split}
        Q_j(k|z) = \frac{Q_j(k,z)}{Q_j(z)} = \frac{n}{j} (d_{j,k}(z) - d_{j,k-1}(z))
    \end{split}
\end{equation}
To show that $Q_j(q_k(z)\leq t) = \mathbb{E}_{z\sim g_j(\cdot)}[h_{j,t}(z)]$, it suffices to consider the following calculations:
\begin{equation}
    \begin{split}
        Q_j(q_k(z)\leq t) &= \frac{n}{j}\sum_{k=1}^n \int \mathbbm{1}\{(z,k): q_k(z) \leq t\} b_{j,k}(z)dz\\
        &=\frac{n}{j}\sum_{k=1}^n \int g_j(z)(d_{j,k}(z) - d_{j,k-1}(z))\mathbbm{1}\{(z,k): q_k(z)\leq t\}dz\\
        &= \int g_j(z)\sum_{k=1}^n \frac{n}{j}(d_{j,k(z) }(z) - d_{j,k-1}(z))\mathbbm{1}\{(z,k): q_k(z)\leq t\}dz\\
        &= \int g_j(z) \sum_{k=1}^n Q_j(k|z)\mathbbm{1}\{(z,k): q_k(z)\leq t\}dz\\
        &= \int g_j(z) h_{j,t}(z)dz; h_{j,t}(z) = \sum_{k=1}^n Q_j(k|z)\mathbbm{1}\{(z,k): q_k(z)\leq t\}\\
        &= \mathbb{E}_{z\sim g_j(\cdot)}[h_{j,t}(z)]
    \end{split}
\end{equation}
\end{proof}
\end{document}